\documentclass[fleqn,usenatbib]{mnras}

\usepackage[T1]{fontenc}
\IfFileExists{newtxtext.sty}{\usepackage{newtxtext,newtxmath}}{\usepackage{mathptmx}}   % Times fonts, as in the MNRAS template
\usepackage{graphicx}
\usepackage{amsmath}
\usepackage{amssymb}

\newcommand{\Rsun}{R_\odot}
\newcommand{\Psun}{P_\odot}
\newcommand{\kms}{km\,s$^{-1}$}
\newcommand{\Ha}{H$\alpha$}

\title[Filament oscillation monitoring]{From snapshots to monitoring: jet after jet turns filament oscillations into a repeatable seismological probe}

\author[S. Tan et al.]{
Song Tan,$^{1,2}$\thanks{E-mail: song.tan@uni-potsdam.de, stan@aip.de}
Alexander Warmuth,$^{2}$
Yuandeng Shen,$^{3}$
Frédéric Schuller,$^{2}$
Yue Fang$^{3}$
and Xinping Zhou$^{4}$
\\
$^{1}$Institut für Physik und Astronomie, Universität Potsdam, Karl-Liebknecht-Straße 24/25, 14476 Potsdam, Germany\\
$^{2}$Leibniz-Institut für Astrophysik Potsdam (AIP), An der Sternwarte 16, 14482 Potsdam, Germany\\
$^{3}$State Key Laboratory of Solar Activity and Space Weather, School of Aerospace, Harbin Institute of Technology, Shenzhen 518055, China\\
$^{4}$College of Physics and Electronic Engineering, Sichuan Normal University, Chengdu 610068, China\\
}

\date{Accepted XXX. Received YYY; in original form ZZZ}
\pubyear{2026}

\begin{document}
\label{firstpage}
\pagerange{\pageref{firstpage}--\pageref{lastpage}}
\maketitle

\begin{abstract}
Filament seismology usually infers a filament's magnetic structure from a single oscillation at one epoch. Here we show that repeated coronal jets can turn it into a monitoring probe. Using GONG \Ha\ and SDO/AIA observations, we analyse ten large-amplitude longitudinal oscillations (LALOs) triggered in one quiescent filament by ten jets during 2011 November 23--29. All jets entered at the southern footpoint and ran along the spine, whereas the filament material oscillated at 19$^\circ$--30$^\circ$ to the spine, along magnetic dips inclined to it. Since successive jets were separated by more than three damping times, each oscillation probes the filament independently. Nine periods lie within 0.95--1.12\,h, implying dip radii of curvature of 93--135\,Mm and minimum field strengths of 17--21\,G, showing that the supporting dips persisted for about six days despite repeated perturbations. The only exception, oscillation~8 (1.40\,h; radius of curvature $\approx$235\,Mm), occurred when a new segment bent the filament into an L shape, and we attribute it to a transient, local reconfiguration of the dips. A single oscillation can thus misrepresent a filament's magnetic structure, whereas jet-triggered sequences provide a baseline for identifying real magnetic changes. Combined with automated detection, they could enable continuous monitoring of filament magnetic structure.\end{abstract}


%==========================================================================
\section{Introduction}
%==========================================================================

Solar filaments are cool and dense plasma structures suspended in the hot corona by magnetic fields \citep{2010SSRv..151..333M,2014LRSP...11....1P,2018LRSP...15....7G}. They frequently oscillate \citep{2014ApJ...786..151S,2014ApJ...795..130S,2019ApJ...883..104S,2022A&A...663A..31N}, and their oscillations sometimes precede eruptions \citep{2006A&A...449L..17I,2008A&A...484..487C,2014ApJ...790..100B,2016ApJ...823L..19Z,2021ApJ...923...74D,2025ApJ...983..143C}. Large-amplitude oscillations (LAOs), with velocity amplitudes above $\sim$10\,\kms, involve most of the filament body and are usually excited by energetic events \citep[see the reviews by][]{2009SSRv..149..283T,2018LRSP...15....3A}. According to the direction of motion with respect to the filament axis, LAOs can be divided into transverse and longitudinal oscillations. Transverse LAOs (LATOs) are restored by magnetic tension \citep{1969SoPh....6...72K} and are mostly triggered by Moreton, EIT and EUV waves or shocks \citep{2002PASJ...54..481E,2004ApJ...608.1124O,2004A&A...418.1101W,2008ApJ...685..629G,2012ApJ...745L..18A,2012ApJ...753...52L,2012ApJ...754....7S,2014ApJ...786..151S,2014ApJ...795..130S,2024ApJ...963..140Z,2024MNRAS.533.3255Z,2025MNRAS.542.1308P,2025A&A...696A.158L,Huang2025ThreeDWave}. In longitudinal LAOs (LALOs), the cool plasma moves approximately along the filament axis \citep{2003ApJ...584L.103J,2006SoPh..236...97J}, and such oscillations are often triggered by nearby flares \citep{2007A&A...471..295V,2012ApJ...760L..10L,2012A&A...542A..52Z,2020A&A...635A.132Z,2024A&A...691A.354L}, coronal jets \citep{2014ApJ...785...79L,2017ApJ...842...27Z,2017ApJ...851...47Z,2023A&A...672A..15J} and filament mergers \citep{2017ApJ...845...94T,2017ApJ...850..143L}.

LALOs are particularly suitable for seismology, because they can be used to diagnose the magnetic field and structure of filaments indirectly. Their restoring force is the component of solar gravity along the magnetic dips that support the filament, so the period is determined almost entirely by the radius of curvature of the dips, $R$, while the requirement that the magnetic tension of the dipped field lines supports the weight of the plasma sets a lower limit on the field strength \citep{2012ApJ...750L...1L,2012ApJ...757...98L,2013A&A...554A.124Z,2018ApJ...856..179Z}. The excitation, damping and mode coupling of LALOs have also been examined in detail with numerical simulations \citep{2015ApJ...799...94T,2020A&A...637A..75L,2021A&A...654A.145L,2023A&A...673A.154L,2020A&A...633A.113A,2021ApJ...912...75L,2023A&A...670A..64J}. With the solar-curvature correction of \citet{2022A&A...660A..54L}, a measured period gives both $R$ and a lower limit of the field strength, $B_{\rm min}$, and such filament seismology has been increasingly applied \citep{2006A&A...449L..17I,2008ApJ...680.1560P,2014ApJ...786..151S,2017ApJ...850..143L,2020A&A...633A..12M,2023MNRAS.520.3080T,2026A&A...708A.342B}.

\begin{figure*}
\centering
\includegraphics[width=0.9\textwidth]{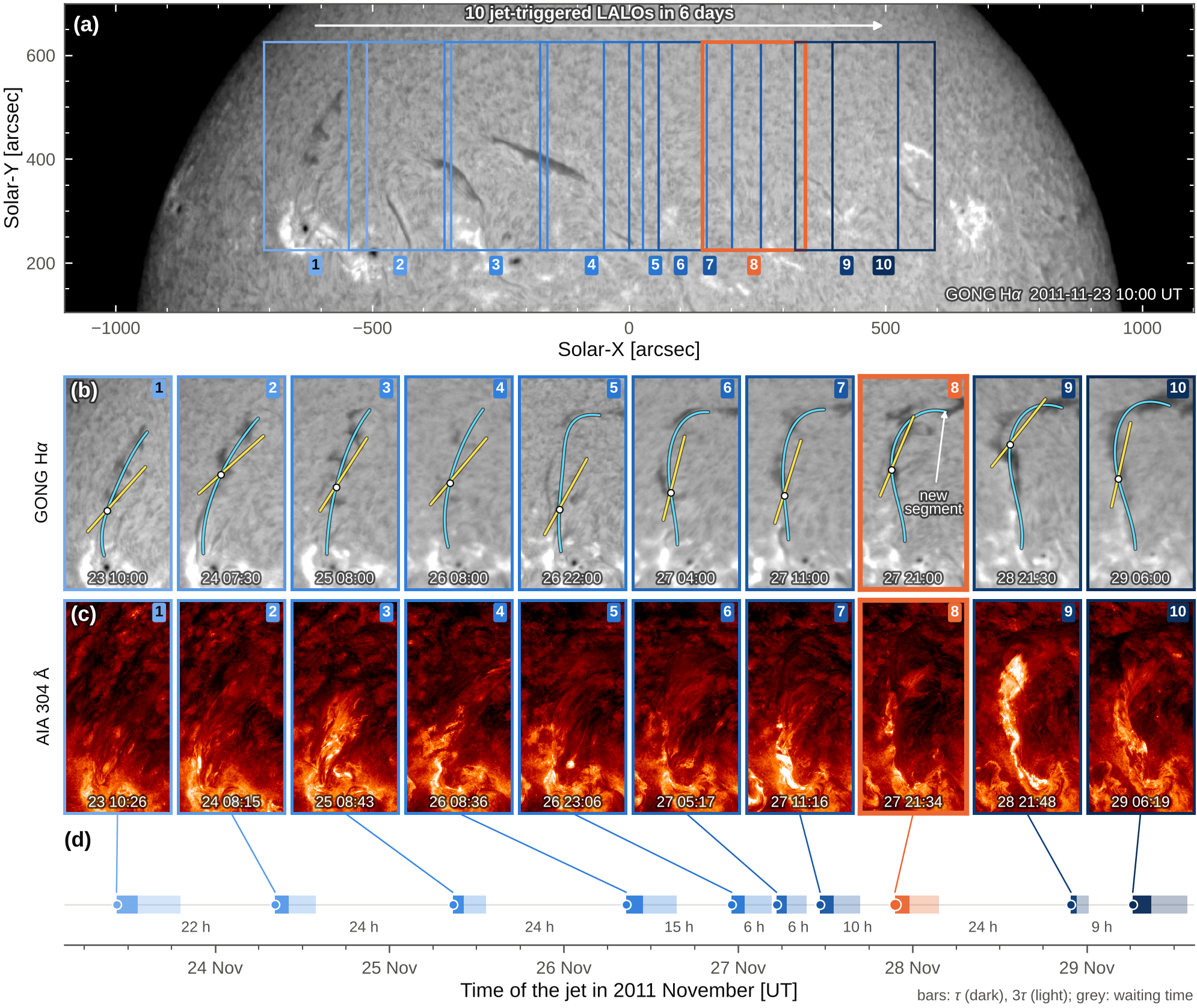}
\caption{The filament, the ten jets and the oscillations triggered by them. Panel (a) is a GONG \Ha\ full-disc image, on which the 200$\times$400\,arcsec$^2$ box of every event is plotted at the position of the filament at the time of that event. Panel (b) shows the \Ha\ cut-outs of these boxes at the first frame of each time--space diagram, i.e. before the jet, with the filament spine (cyan), the selected slit (yellow) and the measuring position (white dot); the events are numbered as in Table~\ref{tab:osc}. The filament keeps its location and orientation throughout, except that a new northern segment (arrowed) develops clearly around oscillation~8 (orange), when the filament takes an L-shaped form. Panel (c) shows the SDO/AIA 304\,\AA\ cut-outs of the same boxes. Panel (d) is the timeline of the jets, in which the dark and light bars mark one and three damping times of the oscillation, respectively, and the grey numbers give the waiting time between successive jets. The events are coloured from light to dark blue in time order, except oscillation~8 (orange).}
\label{fig:overview}
\end{figure*}

Coronal jets, which are produced by the reconnection of emerging flux or by minifilament eruptions \citep{1995Natur.375...42Y,2015Natur.523..437S,2017ApJ...851...67S,2021RSPSA.47700217S,2021ApJ...912L..15T,2022ApJ...926L..39D}, can illuminate the magnetic structure of the filaments they enter \citep{2019ApJ...883..104S,2021A&A...647A.112Z,2022MNRAS.516L..12T} and can cause the oscillation, splitting or eruption of these filaments \citep{2018NewA...65....7T,2025A&A...702A.189T}. Repeated minifilament eruptions can even provide the last perturbation that destabilises a giant filament \citep{2025ApJ...983..143C}. Jet-driven LALOs have also been reproduced by magnetohydrodynamic simulations \citep{2021ApJ...912...75L}. In \citet[][Paper I]{2022MNRAS.516L..12T} and \citet[][Paper II]{2023MNRAS.520.3080T}, we analysed a two-sided-loop jet that entered a long quiescent filament on 2011 November 29. By tracing this jet, we showed that the filament was twisted by at least $5\pi$, and from the oscillations triggered by the jet we derived a dip radius of curvature of about 151\,Mm.

However, nearly all of these seismological inferences are snapshots, which are based on one oscillation of one filament observed at one epoch. In fact, filament oscillations are frequent. The manual GONG catalogue lists about one event per day on the visible disc \citep{2018ApJS..236...35L}, and automated detection \citep{2025A&A...694A.237C} finds about four times as many events in a two-week sample \citep{2026A&A...712A..44C}, so repeated oscillations of the same filament should be common. The few reported cases, however, give a mixed picture. \citet{1966AJ.....71..197R} found four oscillations of one filament with the same period over three days, and several double events in the GONG catalogue also share a period, whereas the clearly different periods in other double events were attributed to forcing or to changes in the filament structure \citep{2018ApJS..236...35L}. \citet{2024A&A...691A.354L} inferred that $R$ of one filament section increased from 111 to 159\,Mm from one day to the next, and the repeated oscillations followed for 12 days in an active-region filament complex often differed in detail from a flux-rope model based on a single magnetogram \citep{2022ApJ...940...34K}. Moreover, repeated jets do not necessarily excite free oscillations. Quasi-periodic jets can sustain a forced oscillation whose period also depends on the driving period \citep{2022A&A...663A..31N}, and three successive jets made a filament rise and oscillate with growing amplitude and period until it erupted \citep{2026ApJ..1006L..39Z}.

\begin{table*}
\centering
\caption{Parameters of the ten jet-triggered LALOs. The column `Jet' gives the time at which the front of the jet reached the measuring position in AIA 304\,\AA\ (Appendix~\ref{app:jets}), $v_{\rm jet}$ is the plane-of-sky speed of the jet front with its 1$\sigma$ error (Fig.~S13 of the supplementary material), and $t_0$ is the first turning point of the fitted curve at the start of the selected points, which is the reference time of equation~(\ref{eq:fit}). $\alpha$ is the angle between the selected slit and the local spine tangent, and since the slit step is 3.75$^\circ$, $\alpha$ is uncertain by at least $\pm1.9^\circ$. $A$, $V$, $P$ and $\tau$ are the displacement amplitude at $t_0$, the velocity amplitude, the period and the damping time from equation~(\ref{eq:fit}), respectively. The values are those of the automatic fit to the time--space diagram, and their uncertainties combine the statistical error with half the difference from the fit to the manually selected points. For oscillations 5 and 7 ($^{a}$), the automatic fit did not converge to a stable solution, so their values come from the fit to the selected points, with the median relative difference of the other events added to the error. $R$ and $B_{\rm min}$ are derived from equation~(\ref{eq:R}), with errors propagated from $\sigma_P$ only, and the density range adds a common systematic factor of $\pm51$\% to $B_{\rm min}$. Oscillation~8 (bold) is the outlier discussed in Section~\ref{sec:osc8}. Fits to the boundaries or the centre of the dark band change $A$ and $V$ by a factor of two or more in some events (Section~\ref{sec:errors}).}
\label{tab:osc}
\begin{tabular}{rccccccccccc}
\hline
No. & Jet & $v_{\rm jet}$ & $t_0$ & $\alpha$ & $A$ & $V$ & $P$ & $\tau$ & $\tau/P$ & $R$ & $B_{\rm min}$ \\
    & (d hh:mm) & (\kms) & (d hh:mm) & ($^\circ$) & (Mm) & (\kms) & (h) & (h) & & (Mm) & (G) \\
\hline
1 & 23 10:26 & $58\pm3$ & 23 11:50 & 22.5 & $25.2\pm3.3$ & $39\pm5$ & $1.12\pm0.01$ & $2.93\pm0.55$ & $2.6\pm0.5$ & $135\pm4$ & $20.7\pm0.3$ \\
2 & 24 08:15 & $78\pm9$ & 24 09:10 & 22.5 & $23.4\pm3.4$ & $39\pm6$ & $1.03\pm0.03$ & $1.87\pm0.19$ & $1.8\pm0.2$ & $112\pm9$ & $18.8\pm0.7$ \\
3 & 25 08:43 & $121\pm7$ & 25 09:37 & 18.8 & $17.8\pm1.9$ & $32\pm3$ & $0.97\pm0.02$ & $1.51\pm0.25$ & $1.6\pm0.3$ & $95\pm3$ & $17.4\pm0.3$ \\
4 & 26 08:36 & $95\pm3$ & 26 09:28 & 26.2 & $15.3\pm1.9$ & $27\pm3$ & $1.00\pm0.04$ & $2.32\pm0.55$ & $2.3\pm0.6$ & $103\pm8$ & $18.1\pm0.7$ \\
5$^{a}$ & 26 23:06 & $65\pm2$ & 26 23:46 & 26.2 & $28.5\pm4.5$ & $52\pm8$ & $0.95\pm0.02$ & $1.83\pm0.42$ & $1.9\pm0.4$ & $93\pm5$ & $17.1\pm0.5$ \\
6 & 27 05:17 & $76\pm5$ & 27 05:45 & 22.5 & $21.8\pm4.0$ & $36\pm7$ & $1.07\pm0.03$ & $1.39\pm0.44$ & $1.3\pm0.4$ & $121\pm7$ & $19.6\pm0.6$ \\
7$^{a}$ & 27 11:16 & $94\pm6$ & 27 12:36 & 22.5 & $21.3\pm3.3$ & $34\pm5$ & $1.08\pm0.03$ & $1.85\pm0.41$ & $1.7\pm0.4$ & $123\pm7$ & $19.8\pm0.6$ \\
\textbf{8} & 27 21:34 & $95\pm7$ & 27 23:00 & 26.2 & $29.7\pm3.4$ & $37\pm4$ & {\boldmath$1.40\pm0.03$} & $2.01\pm0.46$ & $1.4\pm0.3$ & {\boldmath$235\pm13$} & $27.3\pm0.7$ \\
9 & 28 21:48 & $115\pm14$ & 29 00:07 & 30.0 & $24.9\pm3.6$ & $45\pm7$ & $0.96\pm0.05$ & $0.82\pm0.18$ & $0.8\pm0.2$ & $95\pm11$ & $17.4\pm1.0$ \\
10 & 29 06:19 & $72\pm2$ & 29 07:38 & 26.2 & $14.2\pm2.3$ & $23\pm4$ & $1.10\pm0.03$ & $2.50\pm0.62$ & $2.3\pm0.6$ & $129\pm9$ & $20.2\pm0.7$ \\
\hline
\end{tabular}
\end{table*}

In this Letter, we systematically analyse the oscillations of a filament that was repeatedly perturbed by jets. Returning to the filament of Papers I and II, we find that during the six days up to and including the event studied there, ten independent jets each triggered a LALO in this filament. By measuring these oscillations, we obtain a time series, rather than a snapshot, of the seismology of the filament.

%==========================================================================
\section{Observations and method}
\label{sec:method}
%==========================================================================

We used the full-disc \Ha\ images from the Global Oscillation Network Group \citep[GONG;][]{1996Sci...272.1284H} with a cadence of 1\,min, and the 304\,\AA\ images from the Atmospheric Imaging Assembly \citep[AIA;][]{2012SoPh..275...17L} on board the \textit{Solar Dynamics Observatory} \citep[SDO;][]{2012SoPh..275....3P}. The filament was located to the north of active region NOAA 11360, and had a length of about 250\,Mm. We followed it from 2011 November 23 to November 29 
(Fig.~\ref{fig:overview}(a)). In the AIA 304\,\AA\ images, we identified the jets that were launched near the footpoints of the filament and were followed by a periodic displacement of the filament material in \Ha, and in total ten such jet--oscillation pairs were found (see Appendix~\ref{app:jets} for the detailed jet analysis method).

All the oscillations were measured with the same procedure, which is described in Appendix~\ref{app:method}. In brief, we traced the filament spine, placed a slit through the spine point where the oscillation is most evident, and rotated the slit about this point to find the angle $\alpha$ to the local spine tangent at which the time--space diagram shows the clearest oscillation. Points along the oscillating thread were then selected manually and fitted with a damped sinusoid plus a linear drift,
\begin{equation}
s(t) = A\,\sin\!\left[\frac{2\pi (t-t_0)}{P}+\phi\right]e^{-(t-t_0)/\tau} + b\,(t-t_0) + s_0 ,
\label{eq:fit}
\end{equation}
which gives the displacement amplitude $A$, the period $P$, the damping time $\tau$ and the drift speed $b$, and the velocity amplitude is $V=2\pi A/P$. The selection starts once the filament, disturbed by the jet, has recovered a clear structure, and $t_0$ is the first turning point of the fitted curve at the start of the selected points, so that $A$ is the displacement at the first maximum excursion of the regular oscillation.

In addition, the same model was fitted directly to the time--space diagram by an automatic search for the curve along which the moving material is darkest. For eight events, the two fits differ by medians of 2.4\% in $P$, 11\% in $\tau$ and 17\% in $A$, and Table~\ref{tab:osc} lists the automatic fit, which does not depend on the choice of individual points. For oscillations 5 and 7, where several threads overlap, the automatic search does not converge, so the fit to the selected points is listed instead. The uncertainties combine the statistical error with half the difference between the two fits.

For the seismology, we used the pendulum model including the solar curvature \citep{2022A&A...660A..54L}. With $x=P/\Psun$, where $\Psun=2\pi\sqrt{\Rsun/g_0}=2.78$\,h is the cut-off period, $\Rsun=696$\,Mm and $g_0=274$\,m\,s$^{-2}$, we have
\begin{equation}
R=\frac{\Rsun x^2}{1-x^2},\quad
B_{\rm min}=\sqrt{\mu_0\rho g_0R}=(47\pm24)\sqrt{R/\Rsun}\ {\rm G},
\label{eq:R}
\end{equation}
where the numerical coefficient corresponds to prominence densities in the range of $\rho=2\times10^{-11}$--$2\times10^{-10}$\,kg\,m$^{-3}$ \citep{2024A&A...691A.354L}. We propagate $\sigma_P$ into $R$ and $B_{\rm min}$, and list the density range separately because it is a systematic factor common to all events. For consistency, we recomputed the Paper II event ($P=1.18$\,h) with the same constants, which gives $R=153$\,Mm and $B_{\rm min}=22$\,G, compared with 151\,Mm and 23\,G in Paper II.
%==========================================================================
\section{Results}
%==========================================================================

\subsection{A persistent filament hit by ten independent jets}

Fig.~\ref{fig:overview}(b) shows the filament before each jet. We find that its location and orientation in the channel did not change, and that it neither erupted nor disappeared during the whole interval. The waiting times between successive jets (Table~\ref{tab:osc}) were 6.0--24.5\,h (median 14.5\,h), i.e. 3.4--16 times the damping time of the preceding oscillation (Fig.~\ref{fig:overview}(d)). Even for the shortest intervals, the earlier oscillation had decayed to about 5\% of its amplitude at $t_0$ or less when the next jet arrived, so the ten events are independent excitations of the same filament rather than a single forced oscillation \citep[cf.][]{2022A&A...663A..31N}.

The only clear change in the shape of the filament took place on November 27. By the time of oscillation~8, a new segment had fully developed at the northern end of the filament and joined the main body at a large angle, so that the filament changed from an elongated band into an L-shaped structure (Fig.~\ref{fig:overview}(b)). This northern segment remained distinct afterwards, and for this reason the southern and northern parts of the filament were treated separately in Paper II.

\subsection{Oscillation parameters}

The measured parameters of the oscillations are listed in Table~\ref{tab:osc}. The period is the best-determined quantity, with uncertainties of 1--5\%. Nine periods cluster between 0.95 and 1.12\,h (57--67\,min), with a mean and standard deviation of $1.03\pm0.06$\,h ($62\pm4$\,min), which is close to the mean of $58\pm15$\,min in the GONG catalogue \citep{2018ApJS..236...35L}. The scatter among these nine periods (6\%) is larger than most of their individual uncertainties, so it contains real event-to-event variations, method-dependent errors, or both (Section~\ref{sec:errors}). In contrast, oscillation~8 has $P=1.40\pm0.03$\,h, which is 0.36\,h above the mean of the other nine, i.e. six times their standard deviation and 13 times its own uncertainty.

The oscillation direction is equally stable. The selected angles are $\alpha=18.8^\circ$--$30.0^\circ$ with a mean of $24^\circ\pm3^\circ$, which is similar to the 21$^\circ$ found in Paper II and to the peak and mean values (18$^\circ$ and 27$^\circ$) of the angle distribution in the GONG catalogue, and the direction of oscillation~8 (26.2$^\circ$) is not unusual. The damping times are 0.82--2.93\,h, with uncertainties of 10--31\%, and the damping ratios are $\tau/P=0.8$--2.6. The displacement and velocity amplitudes at the first turning point are 14--30\,Mm and 23--52\,\kms, respectively. All these values are typical of LALOs \citep{2018ApJS..236...35L}, and all the drift speeds are below 1.1\,\kms.

\subsection{Seismology as a time series}

\begin{figure}
\centering
\includegraphics[width=0.95\columnwidth]{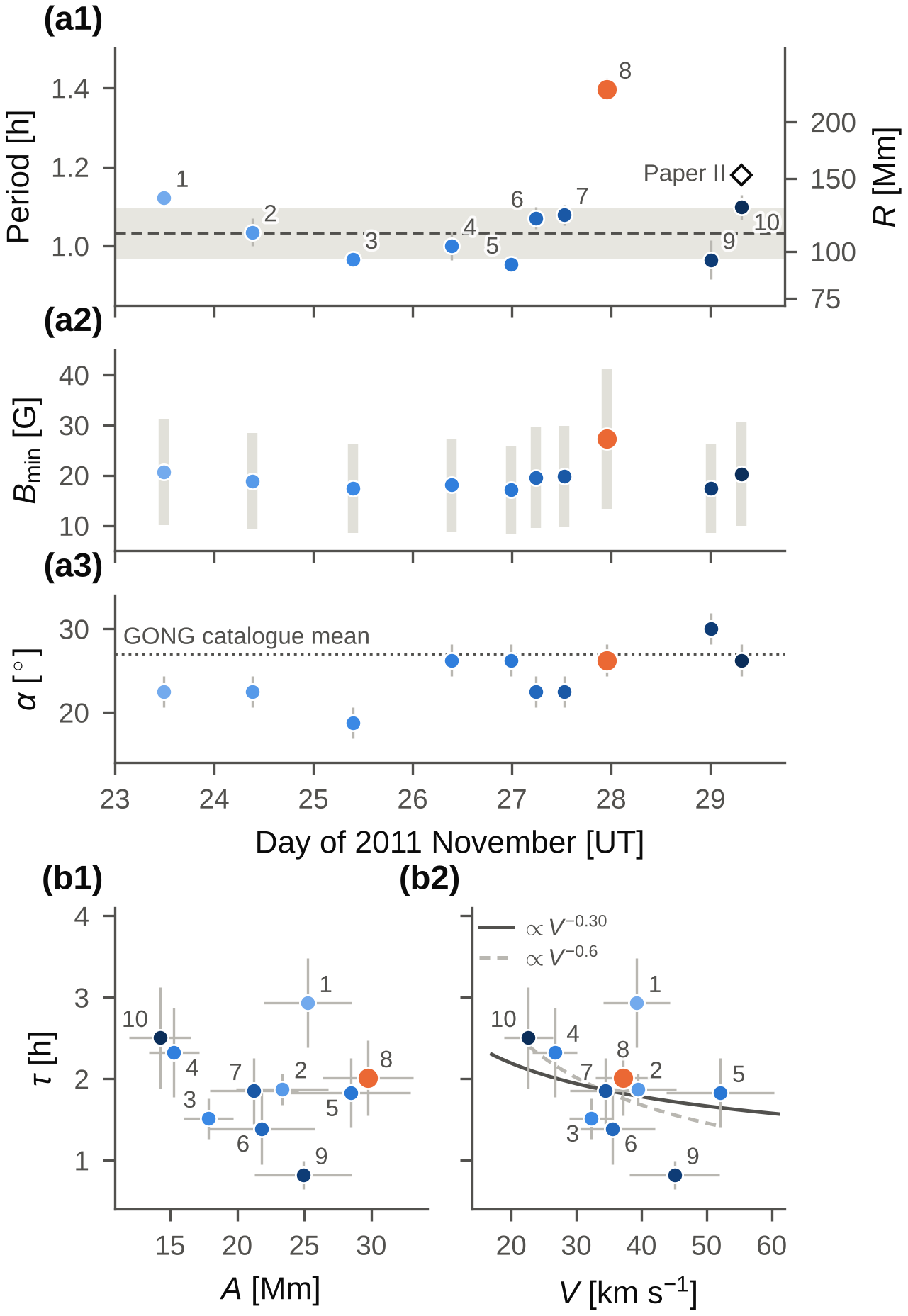}
\caption{Seismology of the filament as a time series (a1--a3), and the damping against the amplitude for the ten oscillations (b1, b2). The symbols are coloured as in Fig.~\ref{fig:overview}, i.e. from light to dark blue in time order, with oscillation~8 in orange and with a larger symbol. Panel (a1) shows the period with $1\sigma$ uncertainties (left axis) and the corresponding dip radius of curvature (right axis, non-linear), and the numbers label the oscillations. The dashed line and the grey band show the mean and standard deviation of the nine events other than oscillation~8, and the open diamond is the Paper II measurement of the event remeasured here as oscillation~10. Panel (a2) shows the minimum field strength for the central density, where the error bars (about the size of the symbols) are propagated from $\sigma_P$ and the grey bars show the range for $\rho=2\times10^{-11}$--$2\times10^{-10}$\,kg\,m$^{-3}$. Panel (a3) shows the angle between the oscillation direction and the spine, with error bars of half the slit step, and the dotted line marks the mean of the GONG catalogue \citep{2018ApJS..236...35L}. Panels (b1) and (b2) show the damping time against the displacement and velocity amplitudes, respectively. In panel (b2), the solid line is the scaling $\tau\propto v_0^{-0.30}$ from the simulations of \citet{2013A&A...554A.124Z}, with $V$ used for $v_0$ and its normalisation fitted to the ten oscillations, and the dashed line is a power law with a free exponent ($-0.6\pm0.5$) from an unweighted least-squares fit.}
\label{fig:seis}
\end{figure}

Fig.~\ref{fig:seis}(a1--a3) shows the seismological quantities as a function of time. For the nine clustered events, equation~(\ref{eq:R}) gives $R=93$--135\,Mm, with propagated errors of 3--11\,Mm, and $B_{\rm min}=17$--21\,G, with propagated errors of at most 1\,G, while oscillation~8 gives $R=235\pm13$\,Mm and $B_{\rm min}=27$\,G. It should be noted that, for a fixed density, $B_{\rm min}$ is a monotonic function of $P$, so the nearly constant $B_{\rm min}$ is not an independent result but restates the stability of the period. Moreover, the $\pm51$\% uncertainty that follows from the density range (grey bars in Fig.~\ref{fig:seis}(a2)) is much larger than the spread between events. The robust result is therefore the geometric one. For about six days and ten independent perturbations, the dips excited by the jets had radii of curvature within a factor of 1.5 of each other, and the plasma moved at a stable angle of about 24$^\circ$ to the spine. The only exception, oscillation~8, sampled dips that were twice as flat.

%==========================================================================
\section{Discussion}
%==========================================================================

\subsection{Why is oscillation 8 so special?}
\label{sec:osc8}

In the pendulum model, the period depends only on the curvature of the dips in which the oscillating plasma resides \citep{2012ApJ...750L...1L,2022A&A...660A..54L}. The long period of oscillation~8 therefore means that this jet set in motion the plasma lying in dips about twice as flat as those excited by the other nine jets. Several simpler explanations can be ruled out. First, the oscillation direction (26.2$^\circ$) and the damping ratio ($\tau/P=1.4$) are typical of the set, so neither the excitation nor the measurement geometry was unusual. Second, the difference is not an amplitude effect, because oscillation~5 had a similar amplitude ($28.5\pm4.5$\,Mm, against $29.7\pm3.4$\,Mm) but one of the shortest periods (0.95\,h). Third, the long period does not depend on the measurement. The fit to the selected points gives 1.38\,h, and the fits to the upper boundary, the centre and the lower boundary of the dark band give 1.40--1.44\,h (Fig.~S11). In addition, projection effects change only the projected amplitude, not the period. Finally, the previous oscillation had decayed for 9\,h after its first turning point, i.e. about five damping times, before the jet that triggered oscillation~8 arrived, so the long period is not a beat with an earlier oscillation.

What does distinguish oscillation~8 is the state of the filament, because it is the only event that occurred just after the new northern segment had fully developed, when the filament had become clearly L-shaped. We suggest that the two are connected. As the new segment formed, the field lines in the junction region were rearranged and new dips were loaded with mass, and these dips, which belong to longer and less sharply curved field lines, oscillate with a longer period. This interpretation agrees with the GONG catalogue, in which clearly different periods in double events coincide with a reconfiguration of the filament \citep{2018ApJS..236...35L}, with the day-to-day change of $R$ reported by \citet{2024A&A...691A.354L}, and with \citet{2017ApJ...850..143L}, who found that the merging of two filaments itself excited a LALO. A related possibility is that the slit of oscillation~8 sampled a different family of dips from the other events, for example at a different height. \citet{2025ApJ...995..104D} found that, within one prominence, $R$ first increases with height from $\sim$90 to $\sim$220\,Mm and then decreases to $\sim$10\,Mm, and simulations also show height-dependent periods \citep{2021A&A...654A.145L}. The two explanations are not mutually exclusive, because a reconfiguration changes which dips are loaded and which are hit by the jet. Since each event was measured at a single, manually chosen location, however, the present data cannot separate them.

Two points are important for seismology. First, the anomaly was short-lived, because oscillations~9 and 10 returned to 0.96--1.10\,h even though the northern segment persisted. This means that the persistent structure that set the typical period of the filament survived the change, and only the part sampled on November 27 departed from it. Similarly, \citet{2026ApJ...999..148K} found periods of $\approx$70\,min at different dips of an elongating filament. Second, if oscillation~8 had been the only event observed, $R\approx235$\,Mm would have been reported for this filament, which is twice the value that describes it for most of the six days. An increase in period has also been discussed as a precursor of eruptions \citep{2014ApJ...790..100B,2026ApJ..1006L..39Z}. Here, however, the single long period was followed neither by a sustained trend nor by an eruption within the interval. Therefore, a change in period needs to be read against a baseline, which only repeated measurements can provide, and this clearly demonstrates the need for continuous monitoring of quiescent filaments.

\subsection{Amplitude, damping and the triggering jets}
\label{sec:jets}

For kink oscillations of coronal loops, larger amplitudes damp faster \citep{2016A&A...590L...5G}. For our oscillations, however, the damping shows no clear dependence on the displacement amplitude (Fig.~\ref{fig:seis}(b1)), and the four largest displacement amplitudes (25--30\,Mm, oscillations 1, 5, 8 and 9) have damping times of 0.8--2.9\,h and damping ratios of 0.8--2.6, which cover the full ranges of the set. For LALOs, the simulations of \citet{2013A&A...554A.124Z} give $\tau\propto l^{1.63}D^{0.66}w^{-1.21}v_0^{-0.30}$ for a prominence of length $l$ in a dip of depth $D$ and width $w$ perturbed with a velocity $v_0$, which means that at fixed geometry larger amplitudes damp faster, but only weakly. Using $V$ for $v_0$ and fixing the exponent, a fit to our damping times gives $\tau=1.8\,{\rm h}\,(V/40\,{\rm km\,s^{-1}})^{-0.30}$ (Fig.~\ref{fig:seis}(b2)). The damping times tend to decrease with $V$, but they scatter about this relation by a factor of 1.4 (rms), which is more than their uncertainties (10--31\%). If the exponent is left free, an unweighted least-squares fit gives an exponent of $-0.6\pm0.5$, which is compatible with $-0.30$. The comparison is therefore weak. The scaling predicts a change of only 22\% over our velocity range (23--52\,\kms), whereas $\tau$ varies by a factor of 3.6 between events, which in the simulations could come from differences in $l$, $D$ and $w$ that we cannot measure. Moreover, $V$ is measured at $t_0$, about one period after the jet, rather than at the excitation.

The same simulations also show that part of the prominence drains to the chromosphere when the initial velocity exceeds the escape speed from the dip, which is $\approx23\sqrt{D/{\rm Mm}}$\,\kms, i.e. about 70\,\kms\ for $D=10$\,Mm. Our velocity amplitudes (23--52\,\kms) stay below this value, the drift speeds are small ($<1.1$\,\kms), and in AIA 304\,\AA\ the darkening after the jets stays at fixed positions along the slices, with no dark material moving towards the footpoints (see the caption of Fig.~S13), so we find no evidence of drainage.

Fig.~\ref{fig:overview}(b, c) shows the filament and the jets together. We can see that all the jets were launched from the same place, i.e. the northern edge of the plage of AR~11360 at the southern end of the filament, and on all seven days the centroids of their earliest brightenings lie within 36\,Mm of each other (Table~S2). Each jet then ran northwards along the filament spine and passed the measuring position, which is 40--107\,Mm from its base (Fig.~S12). Therefore, the jets entered the filament at its southern footpoint rather than hitting it at different places. However, the filament plasma did not oscillate along the jet path, i.e. the spine, but at $\alpha=19^\circ$--$30^\circ$ to it, as expected for plasma moving along dipped field lines that are inclined to the spine \citep{2018ApJS..236...35L}.

The plane-of-sky speeds of the jet fronts were 58--121\,\kms, with a median of 86\,\kms. Interestingly, a faster jet did not produce a larger oscillation (Fig.~S14). The fastest jet, jet~3 (121\,\kms), was followed by one of the smallest amplitudes (17.8\,Mm), whereas the two slowest jets, jets 1 and 5 (58 and 65\,\kms), were followed by two of the three largest amplitudes (25.2 and 28.5\,Mm). The longest damping time (2.9\,h) followed the slowest jet and the shortest one (0.8\,h) followed the second fastest jet, jet~9 (115\,\kms), but the other eight damping times (1.4--2.5\,h) show no order with the jet speed. After the jet front has passed, the \Ha\ time--space diagrams show a large and irregular displacement of dark material, which is partly cool jet material flowing along the slit. The filament recovers a clear structure, and the regular oscillation can be measured, only about one period later, i.e. $t_0$ is 28--138\,min (median 66\,min) after the arrival of the jet front. The amplitudes in Table~\ref{tab:osc} therefore describe the regular oscillation, and the initial excursion, which cannot be separated from the jet flow, can be larger.

\subsection{How reliable are the oscillation parameters?}
\label{sec:errors}

The uncertainties in Table~\ref{tab:osc} are only a lower bound on the true uncertainty, because each measurement also depends on manual choices (steps 1, 2, 4 and 5 in Appendix~\ref{app:method}), of which three matter most. The first is the measuring position on the spine. Different parts of a filament can oscillate with different periods \citep{2023A&A...672A..15J,2024A&A...691A.354L}, while we measured each event only where its oscillation was clearest. The second is the angle, which is sampled in steps of 3.75$^\circ$, and choosing the clearest time--space diagram is a visual judgement. A slit misaligned with the true direction of motion reduces the apparent amplitude and can make an oblique LALO look like a mixture of longitudinal and transverse motions \citep{2017Ap&SS.362..165C}. The third is the selection of points along the oscillating thread, which mainly affects $A$ and $\tau$.

We tested the point selection in two ways. First, the fits to the manually selected points differ from the adopted automatic fits by medians of 2.4\% in $P$, 11\% in $\tau$ and 17\% in $A$ (Section~\ref{sec:method}), and these differences are included in the uncertainties of Table~\ref{tab:osc}. Second, since the dark bands in the time--space diagrams are 12--25\,Mm wide (at half depth), which is comparable to the amplitudes, we repeated the fits for the two half-depth boundaries and the centre of the dark band (Table~S1 and Fig.~S11). The periods change by 2.9\% (median), and the anomaly of oscillation~8 persists for every choice, but the amplitudes range from 0.2 to 1.8 times the adopted values (median 0.8) and the damping times from 0.2 to 3 times. Therefore, the periods are robust, whereas $A$, $V$ and $\tau$ of an individual event can change by a factor of two or more, depending on which part of the thread is followed.

The Paper II event provides a direct test of the measuring position. Remeasured with the present procedure, it gives $P=1.10\pm0.03$\,h, compared with 1.18\,h in Paper II, where the slit was placed differently. The difference of 0.08\,h ($\approx$7\%) is about 2.6 times the uncertainty and is comparable to the scatter of the nine clustered periods. We therefore regard $\sim$0.1\,h as the manual-selection uncertainty of an individual period in this study, which corresponds to about 20\% in $R$. Even with this uncertainty, oscillation~8 lies $\approx$3.6 times this uncertainty above the mean of the other events, so its anomaly is robust. In addition, the seismological model introduces its own systematic uncertainties, because the density enters $B_{\rm min}$ directly and equation~(\ref{eq:R}) assumes a single dip shape for the oscillating plasma.

\subsection{Comparison with other repeated oscillations}

Compared with previous studies of repeated oscillations, this work has three distinct features. First, the target is a single quiescent filament that kept a stable location and neither erupted nor disappeared, rather than a complex of several small active-region filaments. The oscillations in the active-region filament complex studied by \citet{2022ApJ...940...34K} span 27--84\,min, with the shortest ones closer to the periods often reported for transverse oscillations, and $R=19$--233\,Mm, whereas nine of our ten events fall within 57--67\,min, so this quiescent filament was far more homogeneous. Second, every oscillation has the same kind of trigger, i.e. a jet entering at the southern footpoint of the filament, and all of them are measured with the same procedure with explicit errors, so the event-to-event differences are not dominated by different excitations or analysis choices. Third, the sequence is long enough to separate a baseline from a departure from it, with ten events in six days, compared with four events in three days in \citet{1966AJ.....71..197R} and pairs of events in the GONG catalogue \citep{2018ApJS..236...35L}.

The comparison with \citet{2026ApJ..1006L..39Z} is instructive. In their event, three successive jets drove a filament progressively upwards, with increasing amplitude and period, until it erupted. In our event, by contrast, ten jets left the filament in place, with no monotonic trend in period and only one transient departure. The overlying field of this filament has a small decay index (with a mean of 1.08, Paper I), which is well below the threshold of the torus instability \citep{2005ApJ...630L..97T,2006PhRvL..96y5002K}, and the filament is long and low, which favours stability \citep{2012ApJ...744..168L}. These properties may explain why the filament was not driven to instability, although repeated small-scale reconnection can gradually weaken the confinement of a filament \citep{2025A&A...702A..88T}. The two cases therefore suggest that the response of a filament to repeated jets depends on its confinement, and that the time series $P(t)$ is the quantity that distinguishes the two responses. Moreover, in contrast to the forced, decayless oscillation sustained by quasi-periodic jets in \citet{2022A&A...663A..31N} and to the driven winking in the simulations of \citet{2023A&A...675A..31Z}, our jets are separated by several damping times, so that each oscillation is a free response that samples the natural period.

%==========================================================================
\section{Conclusions and outlook}
%==========================================================================

In this Letter, we have reported, for the first time to our knowledge, ten jets that entered a single quiescent filament at its southern footpoint between 2011 November 23 and 29 and each triggered a LALO. We have measured all these oscillations with the same procedure, which combines a fit to manually selected points with an automatic fit. The main results are summarised as follows.
\begin{enumerate}
\item The magnetic structure supporting the filament persisted throughout the week of observations. Nine periods lie within 0.95--1.12\,h, corresponding to $R=93$--135\,Mm and $B_{\rm min}\approx17$--21\,G for the central density, and the angle between the oscillation direction and the spine stays at $24^\circ\pm3^\circ$.
\item The only anomalous event, oscillation~8 ($P=1.40\pm0.03$\,h, $R\approx235$\,Mm), coincided with the formation of a new northern segment that made the filament L-shaped. We interpret it as a local and transient reconfiguration of the dips, after which the typical period was restored.
\item The jets entered the filament at the same southern footpoint on every day and ran along its spine at 58--121\,\kms, while the plasma oscillated at 19$^\circ$--30$^\circ$ to the spine, and faster jets did not produce larger oscillations.
\item Measured at the first turning point, the displacement and velocity amplitudes are 14--30\,Mm and 23--52\,\kms, respectively, and the latter stay below the speed at which simulated prominences drain from their dips. The damping depends at most weakly on the amplitude, and the scaling found in simulations is compatible with our damping times but cannot be tested with them.
\item The uncertainties in Table~\ref{tab:osc} (1--5\% in $P$) do not include the uncertainty introduced by the manual choice of the measuring position and angle, and the remeasurement of the Paper II event indicates an uncertainty of $\sim$10\% for an individual period. Moreover, the amplitudes and damping times depend on which part of the oscillating thread is followed, in some events by a factor of two or more.
\end{enumerate}

A natural next step is to extend the measurement from one position per event to the whole filament. Measuring the oscillation at every position along the spine, for example with pixel-by-pixel spectral methods \citep{2022A&A...666A.195L,2023A&A...672A..15J}, would give a distribution of periods, directions and damping times for each jet. Following how this distribution evolves from jet to jet would then separate changes of the whole filament from changes of one section, which is exactly the ambiguity left by oscillation~8.

Because jets at filament footpoints are frequent, this approach can become routine. The jets can be extracted with the SJET package \citep{2026RASTI...5ag029T}, and the response of the filament can be captured by automated oscillation detection in GONG data \citep{2022A&A...666A.195L,2026A&A...712A..44C}. In this way, every jet becomes a probe of the magnetic field of the filament it hits, and filament seismology can move from snapshots to continuous monitoring of coronal filaments, which also offers a new perspective on the indirect diagnosis of coronal magnetic fields.

\section*{Acknowledgements}
The authors acknowledge the GONG and SDO science teams for providing the data. We thank the anonymous referee for constructive comments that improved the manuscript, in particular the measurement of the amplitudes. The AIP team was supported by the German Space Agency (DLR), grant number \mbox{50 OT 2304}. A.W. also acknowledges funding by the European Union’s Horizon Europe research and innovation programme under grant agreement No. 101134999 (SOLER). Y.S. was supported by the Natural Science Foundation of China (12573059, 12173083).

\section*{Data Availability}
The GONG \Ha\ data are available from the National Solar Observatory (\url{https://gong.nso.edu}) and the SDO/AIA data from the Joint Science Operations Center (\url{http://jsoc.stanford.edu}). The measurement pipeline, including the automatic fitting code, and the data of all ten oscillations (the fitted spine points, the time--space diagrams of the selected slits and the selected points), together with a script that reproduces Table~\ref{tab:osc}, are available at \url{https://github.com/songsolarphysics/filament-oscillation-monitoring}.
\bibliographystyle{mnras}
\bibliography{references}

\appendix

%==========================================================================
\section{The ten triggering jets}
\label{app:jets}
%==========================================================================

The jets are shown in Fig.~\ref{fig:overview}(c). To measure them, we used exposure-normalised AIA 304\,\AA\ cut-outs with a cadence of 1\,min ($330\times450$\,arcsec$^2$, tracked with the solar rotation), from 160\,min before to 80\,min after the first turning point $t_0$ of each oscillation, so that all the events are measured over the same interval. Time--space diagrams were taken along a straight slice from the jet base through the measuring position (Fig.~S12), where the jet base is the centroid of the earliest brightening south of the measuring position (Table~S2). On these diagrams, the leading edge of each jet front was marked by hand at every 10\,Mm along the slice (Fig.~S13). A least-squares straight line through these arrival times then gives the plane-of-sky speed of the front, with its 1$\sigma$ error, and the time at which the front reached the measuring position (Table~\ref{tab:osc}).

%==========================================================================
\section{The measurement procedure}
\label{app:method}
%==========================================================================

The oscillations were measured with a semi-automatic pipeline, in which every step can be rerun independently and the same input reproduces the same slits.

\textit{Data preparation.} For each event, the GONG \Ha\ sub-images around the filament were corrected for the solar differential rotation.

\begin{figure}
\centering
\includegraphics[width=\columnwidth]{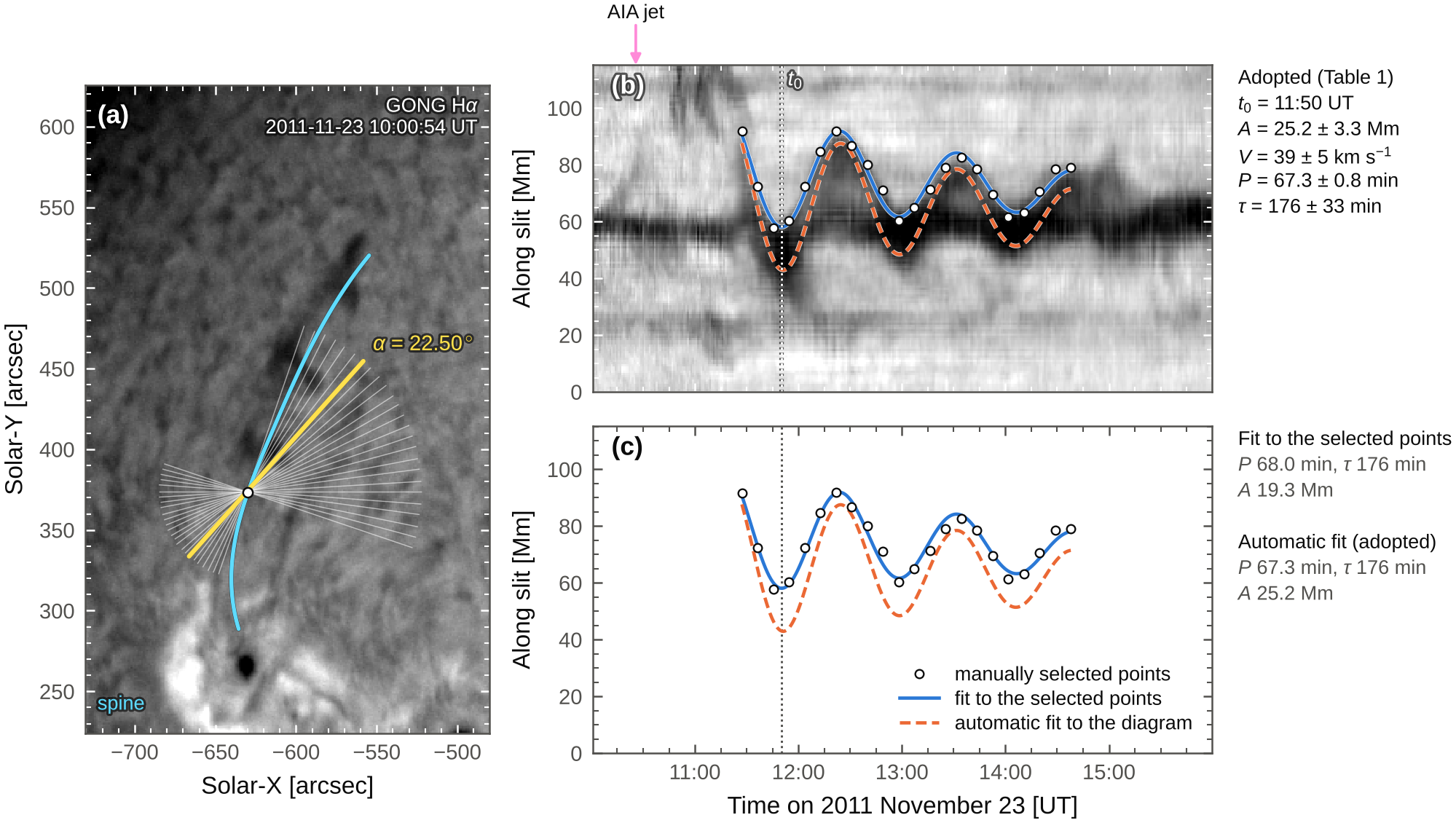}
\caption{The measurement procedure applied to oscillation~1 (2011 November 23). Panel (a) shows the GONG \Ha\ image with the spine (cyan), the 25 rotating slits (white) and the selected slit at 22.5$^\circ$ (yellow), and the white dot marks the measuring position. Panel (b) shows the time--space diagram along the selected slit with the manually selected points (white), the fit to them (blue) and the automatic fit to the diagram (orange, dashed). The dotted line marks $t_0$, the first turning point at the start of the selected points, and the arrow marks the time at which the AIA 304\,\AA\ jet front reached the measuring position. Panel (c) shows the same points and fits of equation~(\ref{eq:fit}) on the same axes as (b) but without the image. The adopted parameters (those of the automatic fit) are listed next to panel (b), and those of the two separate fits are listed next to panel (c).}
\label{fig:method}
\end{figure}

\begin{enumerate}
\item \textit{Spine.} On a representative image of the sequence, five points are selected along the filament, and a cubic parametric spline through them defines the spine, which is sampled at 100 points along the filament.
\item \textit{Measuring position.} Candidate measuring positions are taken at intervals of five spine points, and the position where the oscillation is most evident in their time--space diagrams is adopted (point 65 of 100 for oscillation~1).
\item \textit{Rotating slits.} Because the direction of motion is not known in advance, a straight slit 150 pixels long and 3 pixels wide is placed through the adopted spine point and rotated clockwise from the local spine tangent through 25 angles, from 0$^\circ$ to 90$^\circ$ in steps of 3.75$^\circ$. The slit extends 100 pixels on one side of the spine point and 50 pixels on the other, so that it reaches further on the side towards which the filament material is displaced. For each angle, the intensity is averaged across the slit width in every frame, which gives a time--space diagram.
\item \textit{Angle selection.} The 25 diagrams are inspected together (Fig.~S1 for oscillation~1), and the angle $\alpha$ with the clearest oscillation is selected.
\item \textit{Point selection.} On the selected diagram, 40 guide lines equally spaced in time are overlaid, and a point on the oscillating thread is clicked once per guide line, starting when the filament has recovered a clear structure after the jet, which gives evenly sampled points.
\item \textit{Fitting.} Equation~(\ref{eq:fit}) is fitted to the selected points, from the first selected point on, by non-linear least squares, with $t_0$ set to the first turning point of the fitted curve at the start of the selected points (4--23\,min after the first point). Referring $A$ to the first frame of each time--space diagram instead would increase it by factors of 1.9--3.0 (11 for the rapidly damped oscillation~9), whereas $P$ and $\tau$ would not change. The errors are the larger of the covariance errors and the standard deviations of 1000 fits to residual-bootstrap samples. Distances are converted with 0.773\,Mm\,pixel$^{-1}$, since the solar radius of 695.7\,Mm spans 900 pixels in the remapped GONG images, and the frame times, taken from the headers, are interpolated onto a 1-min grid.
\item \textit{Automatic fit.} A darkness map is formed from the selected diagram by subtracting from each position its temporal median, smoothing slightly and normalising by the robust standard deviation, so that static dark structures are suppressed and the moving filament material stands out (Fig.~S15). The curve of equation~(\ref{eq:fit}) that maximises the mean darkness within $\pm$1 or $\pm$2 pixels of it is then found by differential evolution, with $t_0$ kept from the fit to the selected points and with the period and amplitude allowed to vary within $\pm20$\% and 0.4--1.8 times their values in that fit. A solution is accepted only if it does not lie on the boundary of this range and its period changes by less than 2\,min between three random seeds and two band widths. The accepted solutions give the values in Table~\ref{tab:osc}.
\item \textit{Thread-width test.} In every frame, the two edges where the intensity deficit of the dark band falls to half of its maximum are located near the fit to the selected points, and their mid-point defines the centre of the dark band. Each of the three tracks is then fitted with equation~(\ref{eq:fit}) using a robust (soft-L1) loss.
\end{enumerate}
Fig.~\ref{fig:method} illustrates the procedure for oscillation~1, in which the position is fixed first and the direction is then optimised at that position. Steps 1, 2, 4 and 5 involve human judgement and are the origin of the systematic uncertainties discussed in Section~\ref{sec:errors}. In particular, each event samples the dips where its oscillation is clearest, which are not necessarily in the same part of the filament.

\bsp
\label{lastpage}
\end{document}

\maketitle

\begin{figure}[!htbp]
\centering
\includegraphics[width=\textwidth]{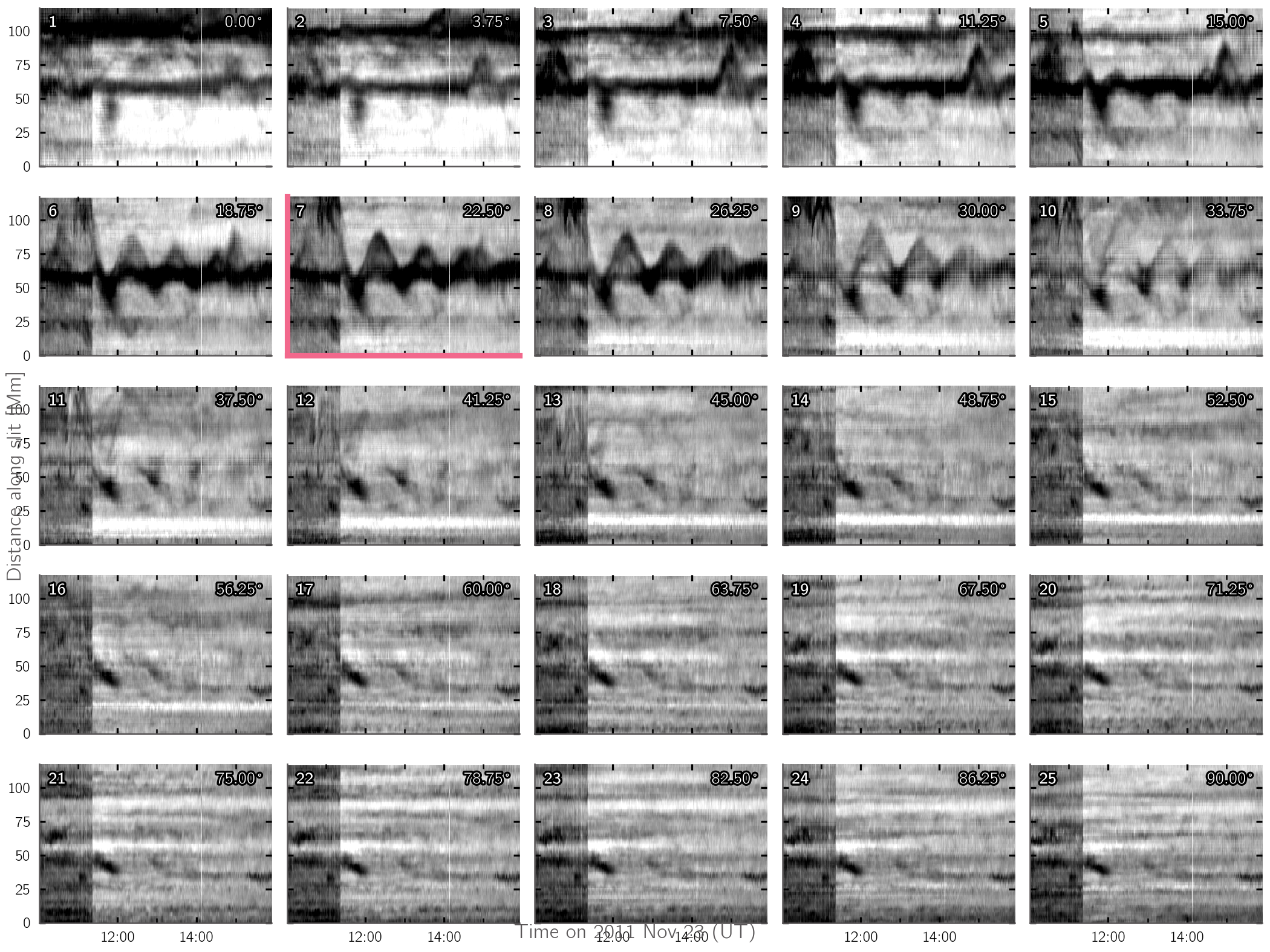}
\caption{Time--space diagrams of oscillation~1 (2011 November 23, starting 10:00\,UT) along all 25 rotating slits. Every slit is 150 pixels (116\,Mm) long and 3 pixels wide, passes through the same point of the filament spine (100 pixels on one side and 50 on the other), and is rotated clockwise from the local spine tangent from $0^\circ$ (panel~1) to $90^\circ$ (panel~25) in steps of $3.75^\circ$; panels are ordered left to right and top to bottom. In each panel the horizontal axis is time and the vertical axis is distance along the slit. The oscillation is clearest at $\alpha=22.5^\circ$ (panel~7), which was selected for the fit shown in Fig.~B1 of the Letter. This figure illustrates the angle-selection step (step~4 in Appendix~B of the Letter), which is a visual judgement and one source of the systematic uncertainty discussed in Section~4.3 of the Letter.}
\label{fig:s1}
\end{figure}

\begin{figure}[!htbp]
\centering
\includegraphics[width=\textwidth]{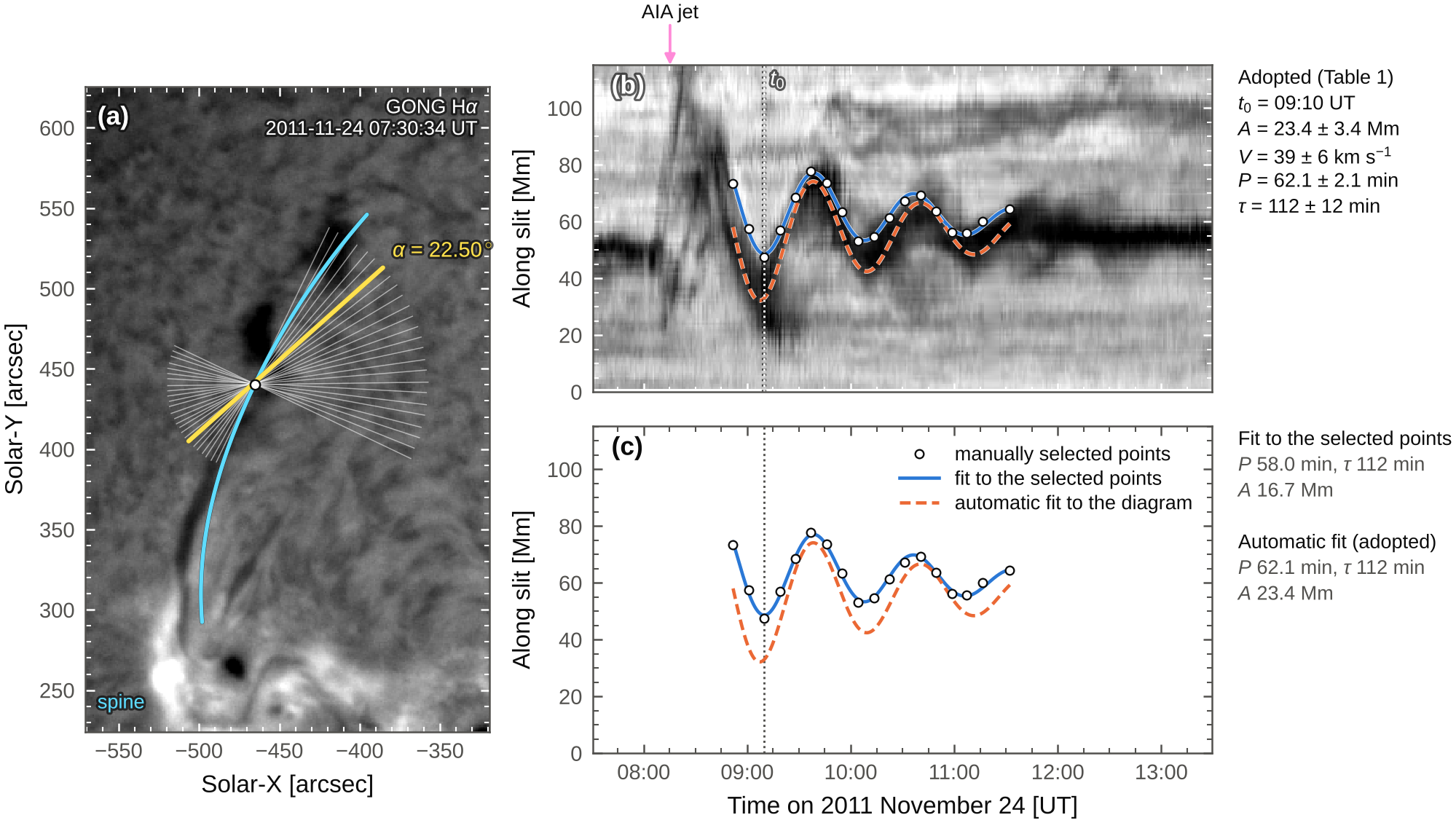}
\caption{Measurement of oscillation~2 (2011 November 24, from 07:30\,UT), in the same format as Fig.~B1 of the Letter. (a) GONG H$\alpha$ image (first frame) with the filament spine (cyan), the 25 rotating slits (white) and the selected slit at $\alpha=22.50^\circ$ (yellow); the white dot marks the measuring position. (b) Time--space diagram along the selected slit with the manually selected points (white), the fit to them (blue) and the automatic fit to the diagram (orange, dashed); the dotted line marks the first turning point $t_0$, and the arrow the time at which the AIA 304\,\AA\ jet front reached the measuring position. (c) The same points and fits on the axes of (b), without the image. Adopted parameters (Table~1 of the Letter): $t_0$ = 09:10\,UT, $A=23.4\pm3.4$\,Mm, $V=39\pm6$\,km\,s$^{-1}$, $P=62.1\pm2.1$\,min, $\tau=112\pm12$\,min.}
\label{fig:s2}
\end{figure}

\begin{figure}[!htbp]
\centering
\includegraphics[width=\textwidth]{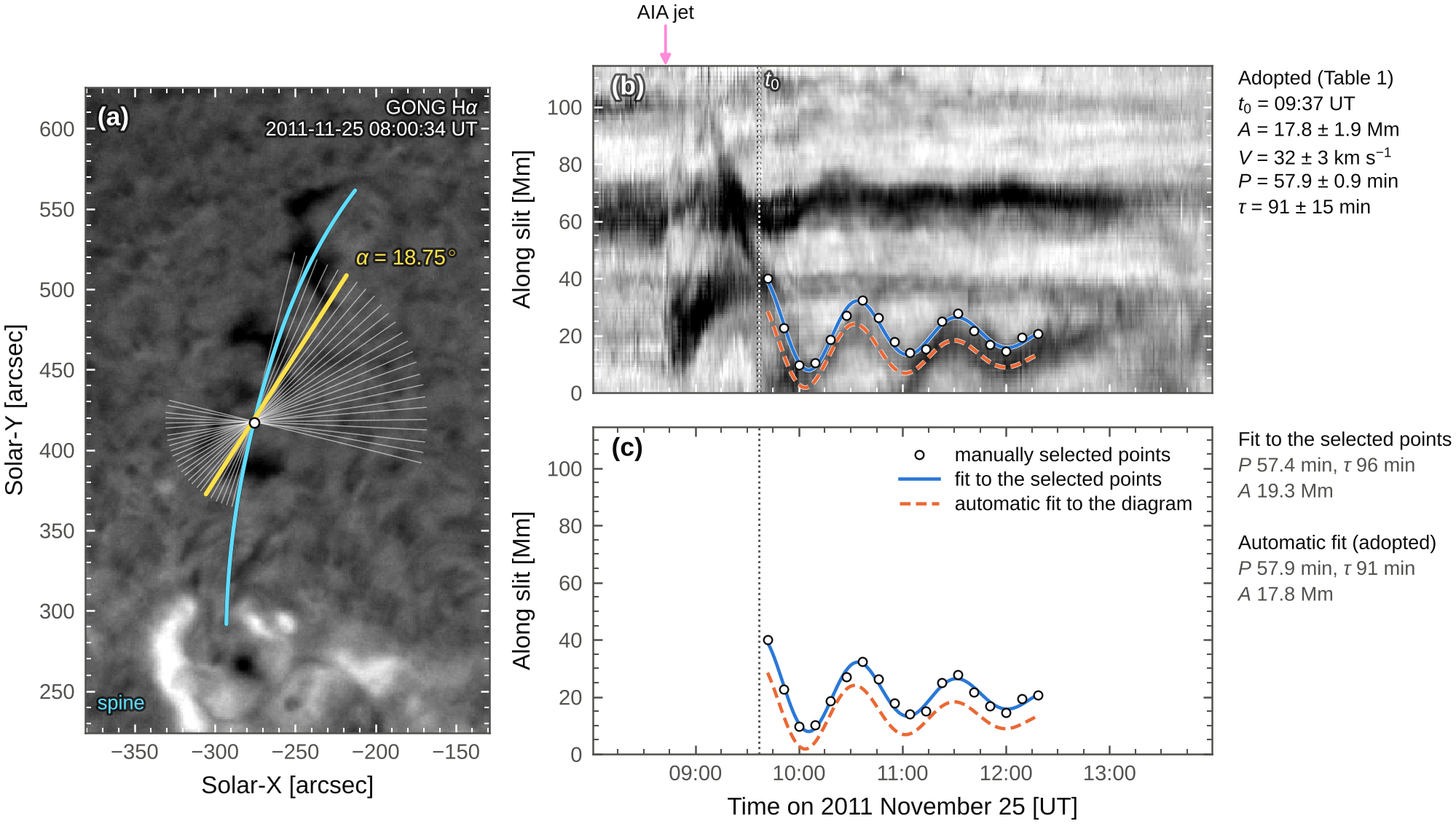}
\caption{Measurement of oscillation~3 (2011 November 25, from 08:00\,UT), in the same format as Fig.~B1 of the Letter. (a) GONG H$\alpha$ image (first frame) with the filament spine (cyan), the 25 rotating slits (white) and the selected slit at $\alpha=18.75^\circ$ (yellow); the white dot marks the measuring position. (b) Time--space diagram along the selected slit with the manually selected points (white), the fit to them (blue) and the automatic fit to the diagram (orange, dashed); the dotted line marks the first turning point $t_0$, and the arrow the time at which the AIA 304\,\AA\ jet front reached the measuring position. (c) The same points and fits on the axes of (b), without the image. Adopted parameters (Table~1 of the Letter): $t_0$ = 09:37\,UT, $A=17.8\pm1.9$\,Mm, $V=32\pm3$\,km\,s$^{-1}$, $P=57.9\pm0.9$\,min, $\tau=91\pm15$\,min.}
\label{fig:s3}
\end{figure}

\begin{figure}[!htbp]
\centering
\includegraphics[width=\textwidth]{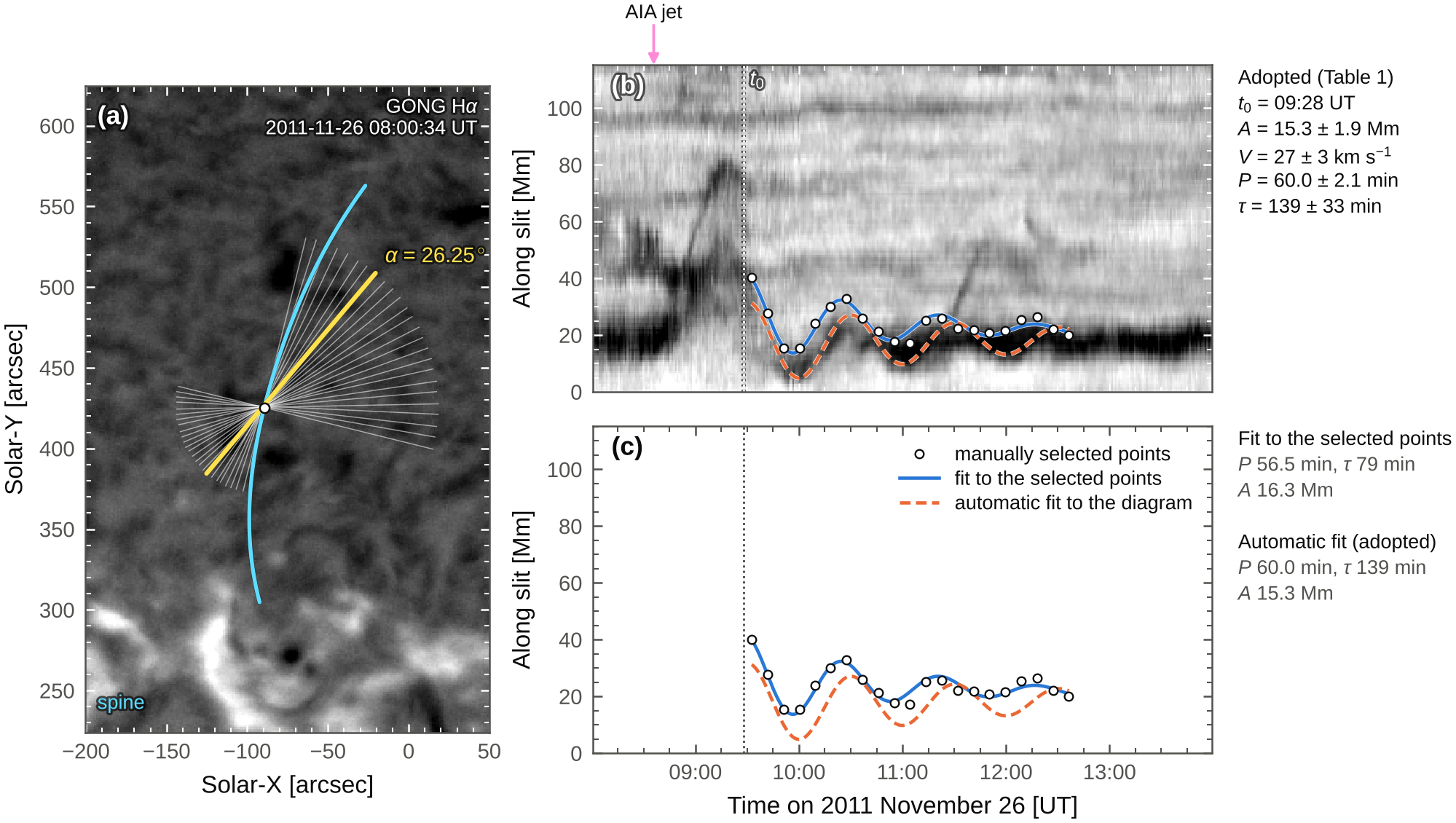}
\caption{Measurement of oscillation~4 (2011 November 26, from 08:00\,UT), in the same format as Fig.~B1 of the Letter. (a) GONG H$\alpha$ image (first frame) with the filament spine (cyan), the 25 rotating slits (white) and the selected slit at $\alpha=26.25^\circ$ (yellow); the white dot marks the measuring position. (b) Time--space diagram along the selected slit with the manually selected points (white), the fit to them (blue) and the automatic fit to the diagram (orange, dashed); the dotted line marks the first turning point $t_0$, and the arrow the time at which the AIA 304\,\AA\ jet front reached the measuring position. (c) The same points and fits on the axes of (b), without the image. Adopted parameters (Table~1 of the Letter): $t_0$ = 09:28\,UT, $A=15.3\pm1.9$\,Mm, $V=27\pm3$\,km\,s$^{-1}$, $P=60.0\pm2.1$\,min, $\tau=139\pm33$\,min. A few selected points of the first cycle lie at the edge of, or outside, the dark thread (around 09:30--10:00\,UT). The automatic fit, which follows the darkest moving material, gives a similar period but a longer damping time (Table~\ref{tab:s1}); the adopted values are those of the automatic fit.}
\label{fig:s4}
\end{figure}

\begin{figure}[!htbp]
\centering
\includegraphics[width=\textwidth]{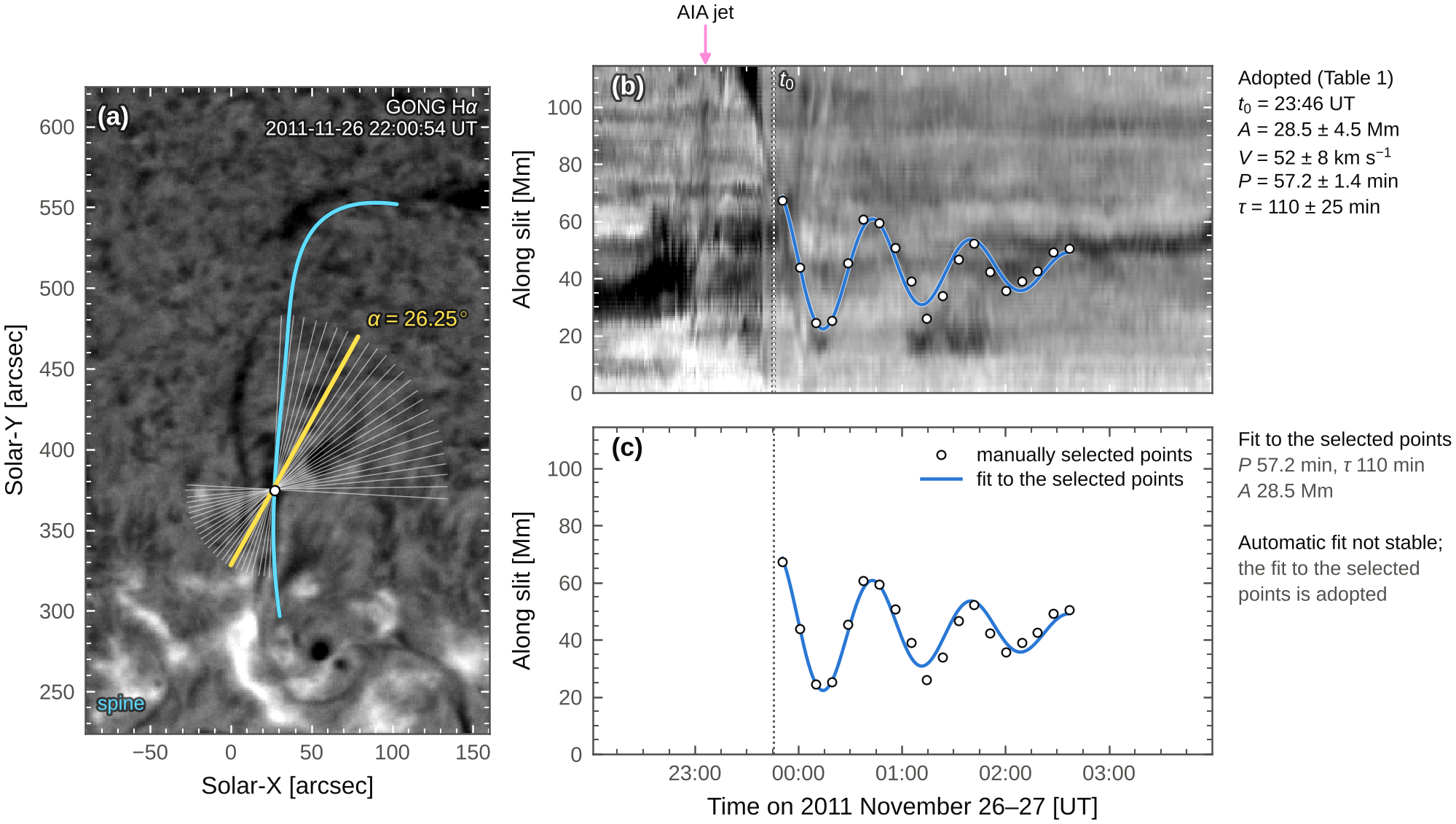}
\caption{Measurement of oscillation~5 (2011 November 26, from 22:00\,UT), in the same format as Fig.~B1 of the Letter. (a) GONG H$\alpha$ image (first frame) with the filament spine (cyan), the 25 rotating slits (white) and the selected slit at $\alpha=26.25^\circ$ (yellow); the white dot marks the measuring position. (b) Time--space diagram along the selected slit with the manually selected points (white), the fit to them (blue) and the automatic fit to the diagram (orange, dashed); the dotted line marks the first turning point $t_0$, and the arrow the time at which the AIA 304\,\AA\ jet front reached the measuring position. (c) The same points and fits on the axes of (b), without the image. Adopted parameters (Table~1 of the Letter): $t_0$ = 23:46\,UT, $A=28.5\pm4.5$\,Mm, $V=52\pm8$\,km\,s$^{-1}$, $P=57.2\pm1.4$\,min, $\tau=110\pm25$\,min. Several threads overlap in this diagram, and the automatic search does not converge to a stable solution; the adopted values are those of the fit to the selected points.}
\label{fig:s5}
\end{figure}

\begin{figure}[!htbp]
\centering
\includegraphics[width=\textwidth]{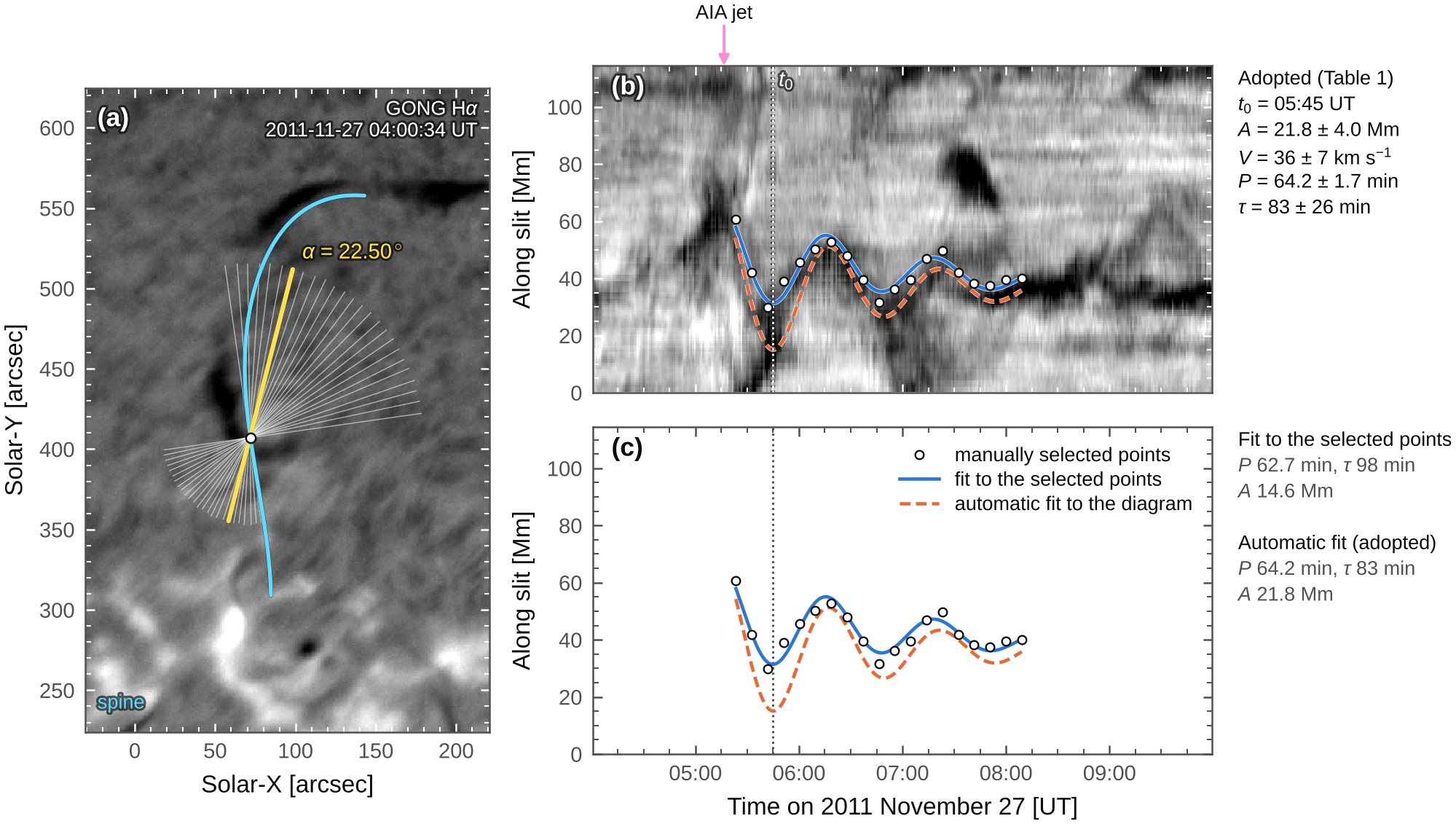}
\caption{Measurement of oscillation~6 (2011 November 27, from 04:00\,UT), in the same format as Fig.~B1 of the Letter. (a) GONG H$\alpha$ image (first frame) with the filament spine (cyan), the 25 rotating slits (white) and the selected slit at $\alpha=22.50^\circ$ (yellow); the white dot marks the measuring position. (b) Time--space diagram along the selected slit with the manually selected points (white), the fit to them (blue) and the automatic fit to the diagram (orange, dashed); the dotted line marks the first turning point $t_0$, and the arrow the time at which the AIA 304\,\AA\ jet front reached the measuring position. (c) The same points and fits on the axes of (b), without the image. Adopted parameters (Table~1 of the Letter): $t_0$ = 05:45\,UT, $A=21.8\pm4.0$\,Mm, $V=36\pm7$\,km\,s$^{-1}$, $P=64.2\pm1.7$\,min, $\tau=83\pm26$\,min. An earlier jet, at 04:04\,UT, faded at about the measuring position (Fig.~\ref{fig:s13}); the dark thread stayed at rest until the second jet arrived.}
\label{fig:s6}
\end{figure}

\begin{figure}[!htbp]
\centering
\includegraphics[width=\textwidth]{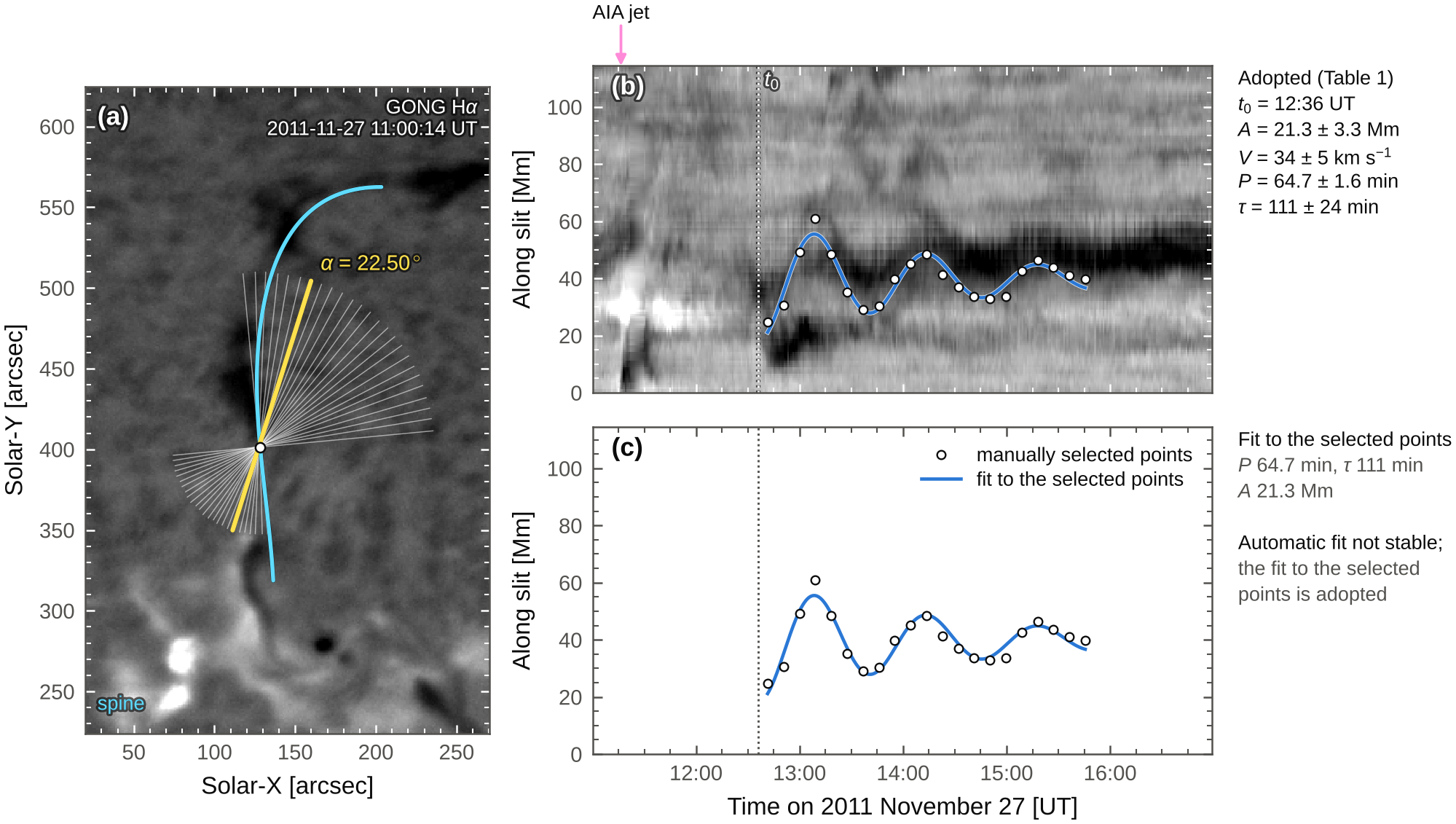}
\caption{Measurement of oscillation~7 (2011 November 27, from 11:00\,UT), in the same format as Fig.~B1 of the Letter. (a) GONG H$\alpha$ image (first frame) with the filament spine (cyan), the 25 rotating slits (white) and the selected slit at $\alpha=22.50^\circ$ (yellow); the white dot marks the measuring position. (b) Time--space diagram along the selected slit with the manually selected points (white), the fit to them (blue) and the automatic fit to the diagram (orange, dashed); the dotted line marks the first turning point $t_0$, and the arrow the time at which the AIA 304\,\AA\ jet front reached the measuring position. (c) The same points and fits on the axes of (b), without the image. Adopted parameters (Table~1 of the Letter): $t_0$ = 12:36\,UT, $A=21.3\pm3.3$\,Mm, $V=34\pm5$\,km\,s$^{-1}$, $P=64.7\pm1.6$\,min, $\tau=111\pm24$\,min. The automatic search does not converge to a stable solution, and some selected points of the first cycle (12:40--13:10\,UT) lie at the edge of the dark thread; the adopted values are those of the fit to the selected points and are less certain than for the other events. An earlier jet, at 09:48\,UT, before the start of this diagram, faded near the measuring position.}
\label{fig:s7}
\end{figure}

\begin{figure}[!htbp]
\centering
\includegraphics[width=\textwidth]{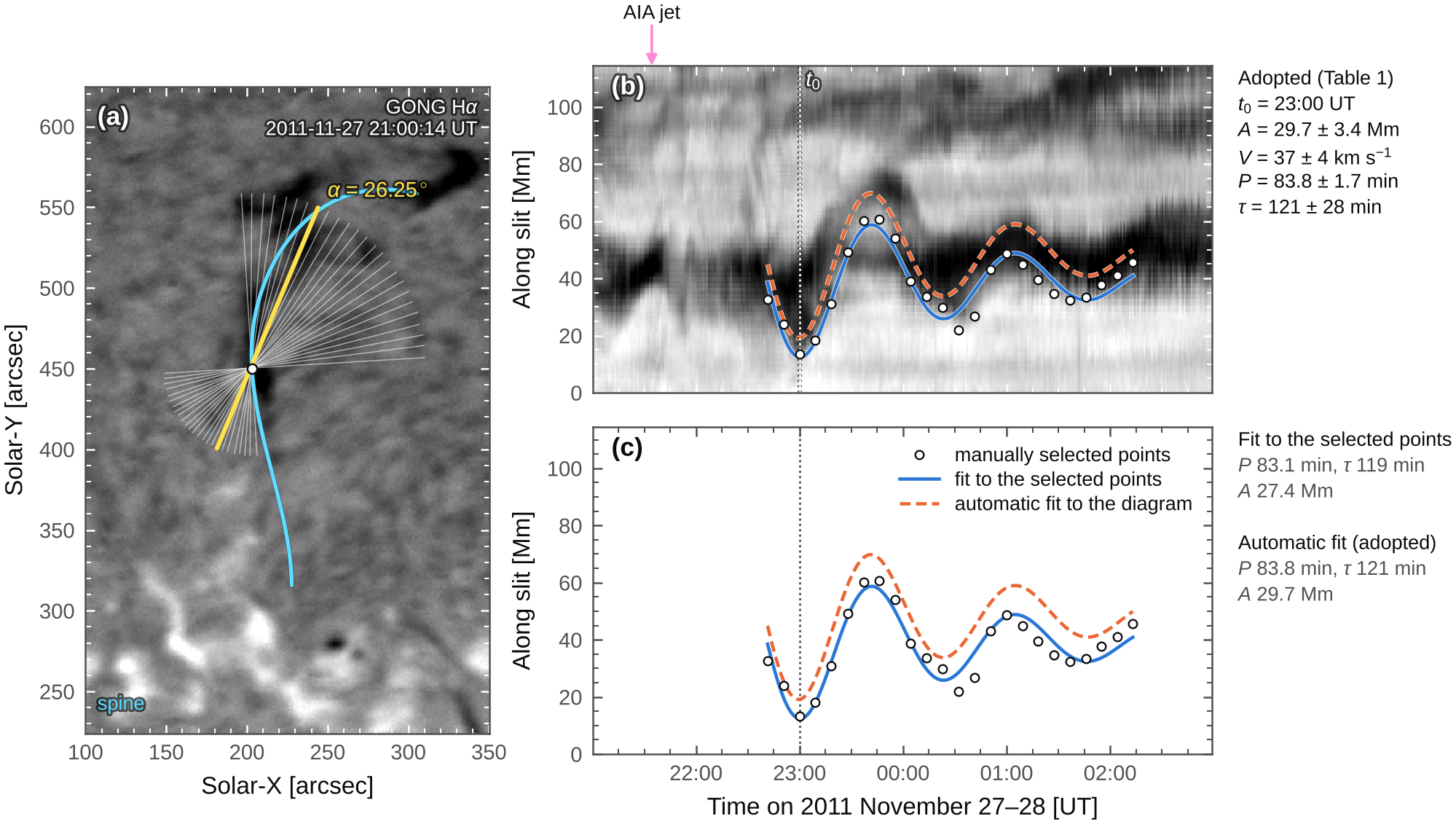}
\caption{Measurement of oscillation~8 (2011 November 27, from 21:00\,UT), in the same format as Fig.~B1 of the Letter. (a) GONG H$\alpha$ image (first frame) with the filament spine (cyan), the 25 rotating slits (white) and the selected slit at $\alpha=26.25^\circ$ (yellow); the white dot marks the measuring position. (b) Time--space diagram along the selected slit with the manually selected points (white), the fit to them (blue) and the automatic fit to the diagram (orange, dashed); the dotted line marks the first turning point $t_0$, and the arrow the time at which the AIA 304\,\AA\ jet front reached the measuring position. (c) The same points and fits on the axes of (b), without the image. Adopted parameters (Table~1 of the Letter): $t_0$ = 23:00\,UT, $A=29.7\pm3.4$\,Mm, $V=37\pm4$\,km\,s$^{-1}$, $P=83.8\pm1.7$\,min, $\tau=121\pm28$\,min. This is the long-period event discussed in Section~4.1 of the Letter; it coincides with the formation of the new northern segment, when the filament is L-shaped. In the first cycle, the selected points lie close to the lower boundary of the dark band in this orientation; Fig.~\ref{fig:s11} compares fits to both boundaries and to the centre of the band.}
\label{fig:s8}
\end{figure}

\begin{figure}[!htbp]
\centering
\includegraphics[width=\textwidth]{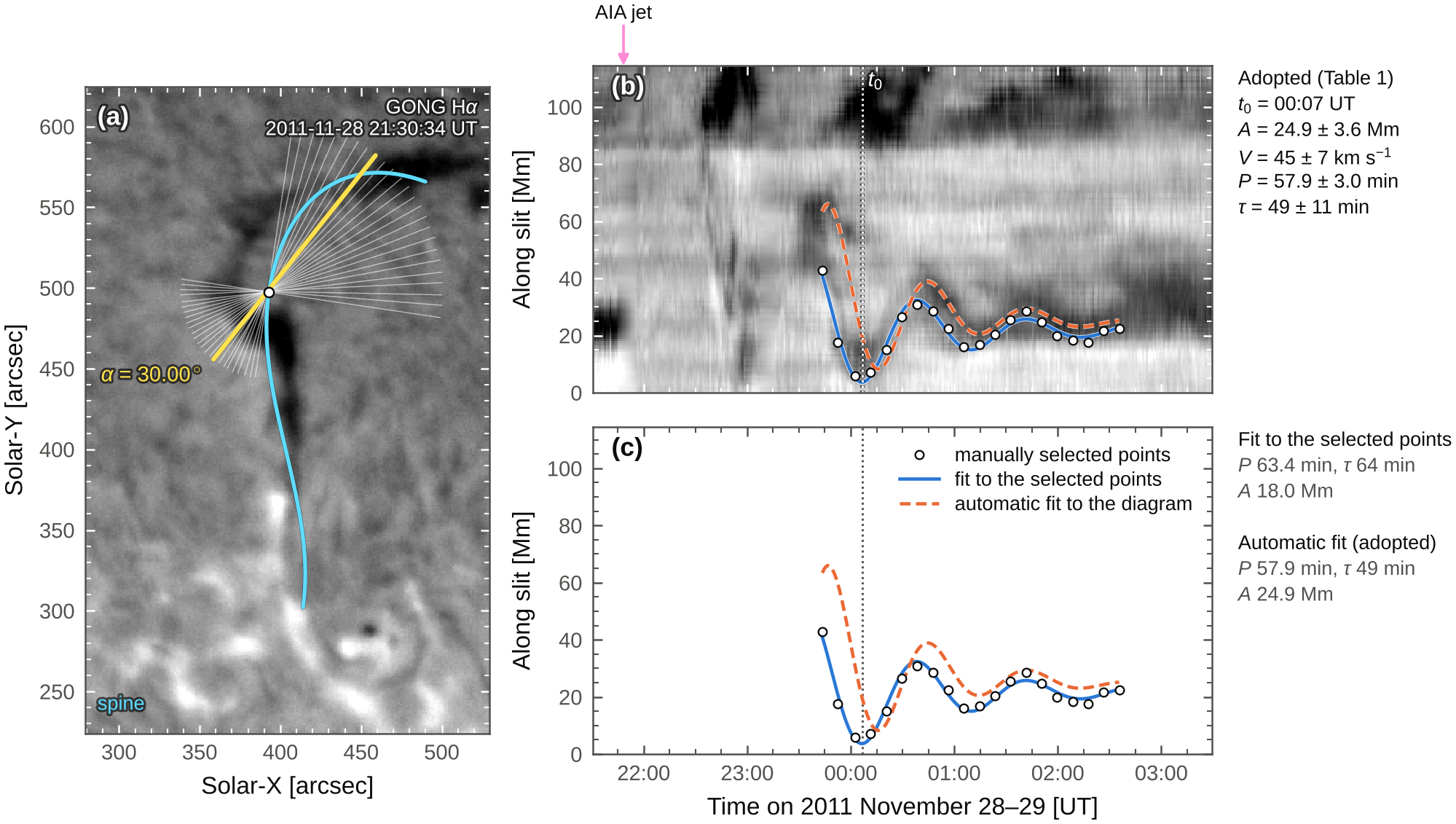}
\caption{Measurement of oscillation~9 (2011 November 28, from 21:30\,UT), in the same format as Fig.~B1 of the Letter. (a) GONG H$\alpha$ image (first frame) with the filament spine (cyan), the 25 rotating slits (white) and the selected slit at $\alpha=30.00^\circ$ (yellow); the white dot marks the measuring position. (b) Time--space diagram along the selected slit with the manually selected points (white), the fit to them (blue) and the automatic fit to the diagram (orange, dashed); the dotted line marks the first turning point $t_0$, and the arrow the time at which the AIA 304\,\AA\ jet front reached the measuring position. (c) The same points and fits on the axes of (b), without the image. Adopted parameters (Table~1 of the Letter): $t_0$ = 00:07\,UT, $A=24.9\pm3.6$\,Mm, $V=45\pm7$\,km\,s$^{-1}$, $P=57.9\pm3.0$\,min, $\tau=49\pm11$\,min. Because this oscillation is the most strongly damped of the set, its amplitude depends most on the reference time; it is quoted at the first turning point $t_0$.}
\label{fig:s9}
\end{figure}

\begin{figure}[!htbp]
\centering
\includegraphics[width=\textwidth]{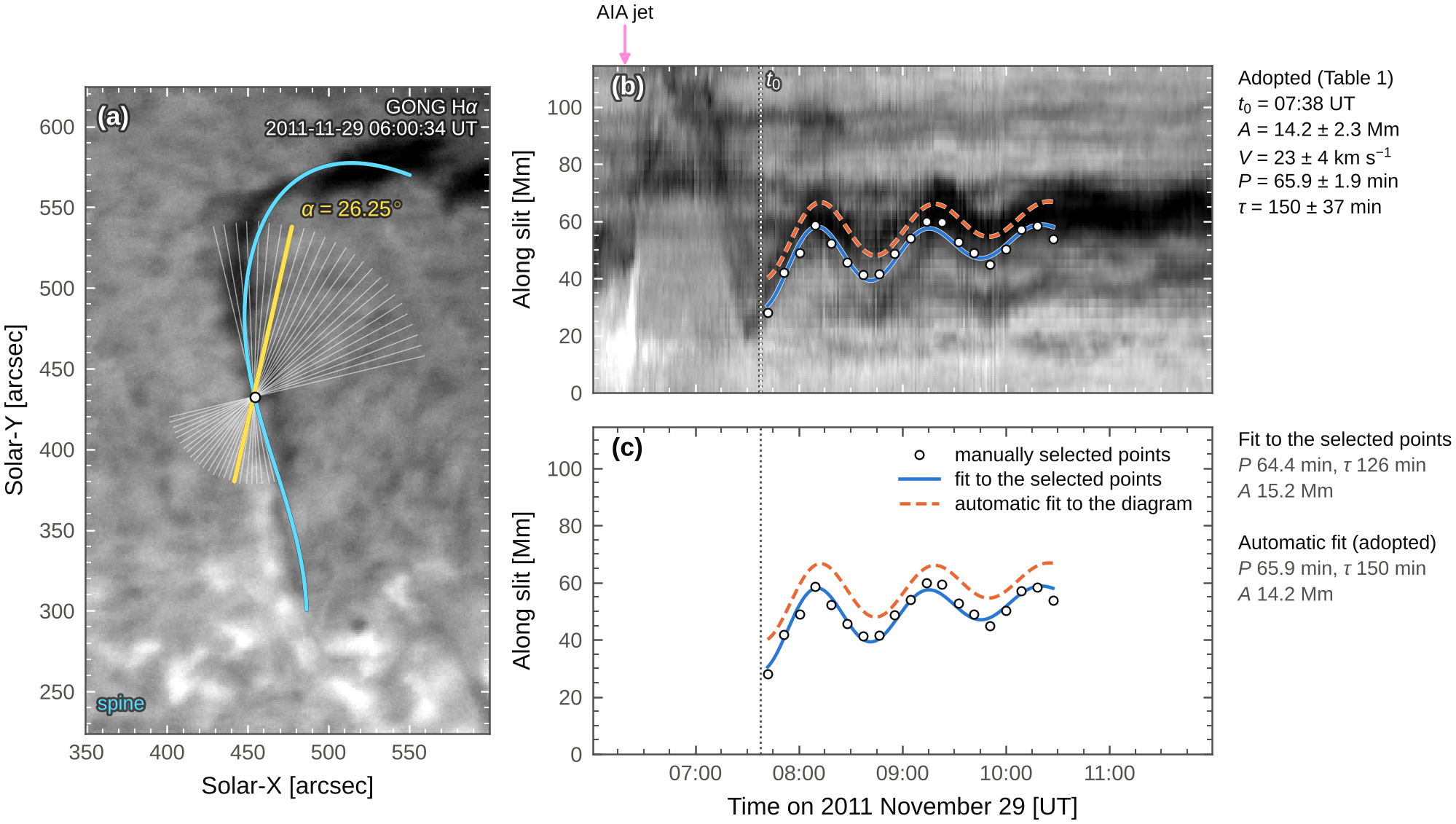}
\caption{Measurement of oscillation~10 (2011 November 29, from 06:00\,UT), in the same format as Fig.~B1 of the Letter. (a) GONG H$\alpha$ image (first frame) with the filament spine (cyan), the 25 rotating slits (white) and the selected slit at $\alpha=26.25^\circ$ (yellow); the white dot marks the measuring position. (b) Time--space diagram along the selected slit with the manually selected points (white), the fit to them (blue) and the automatic fit to the diagram (orange, dashed); the dotted line marks the first turning point $t_0$, and the arrow the time at which the AIA 304\,\AA\ jet front reached the measuring position. (c) The same points and fits on the axes of (b), without the image. Adopted parameters (Table~1 of the Letter): $t_0$ = 07:38\,UT, $A=14.2\pm2.3$\,Mm, $V=23\pm4$\,km\,s$^{-1}$, $P=65.9\pm1.9$\,min, $\tau=150\pm37$\,min. This is the event studied in Paper~II (Tan et al. 2023), remeasured here with the same procedure as the other oscillations.}
\label{fig:s10}
\end{figure}

\begin{figure}[!htbp]
\centering
\includegraphics[width=\textwidth]{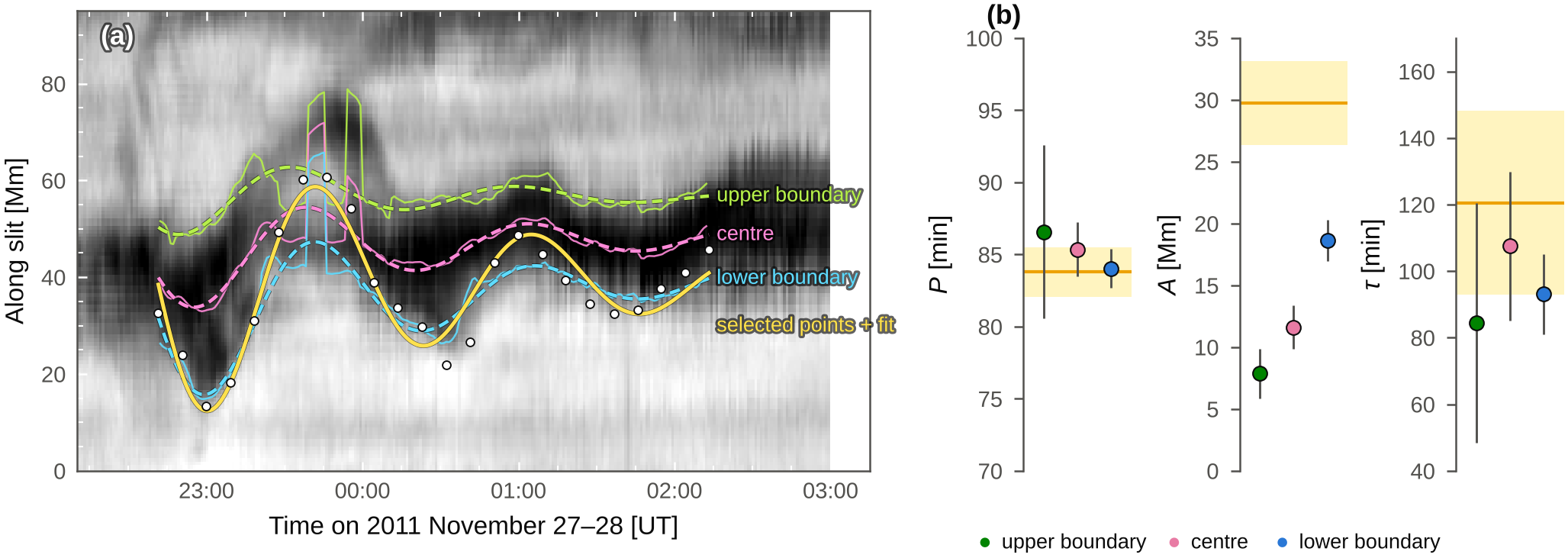}
\caption{Thread-width test for oscillation~8. (a) Time--space diagram along the selected slit with the half-depth upper boundary (green), the centre (pink) and the lower boundary (cyan) of the dark band, each with the fit of equation~(1) (dashed), and the manually selected points with their fit (yellow). (b) Period, displacement amplitude at $t_0$ and damping time of the three tracks; the yellow line and band show the adopted value and its uncertainty (Table~1 of the Letter). The period is 84--87\,min for every track, so the long period of this event does not depend on which part of the thread is followed, whereas the amplitude ranges from 8 to 19\,Mm for the tracks and is 27--30\,Mm for the fit to the selected points and the automatic fit.}
\label{fig:s11}
\end{figure}

\begin{figure}[!htbp]
\centering
\includegraphics[width=\textwidth]{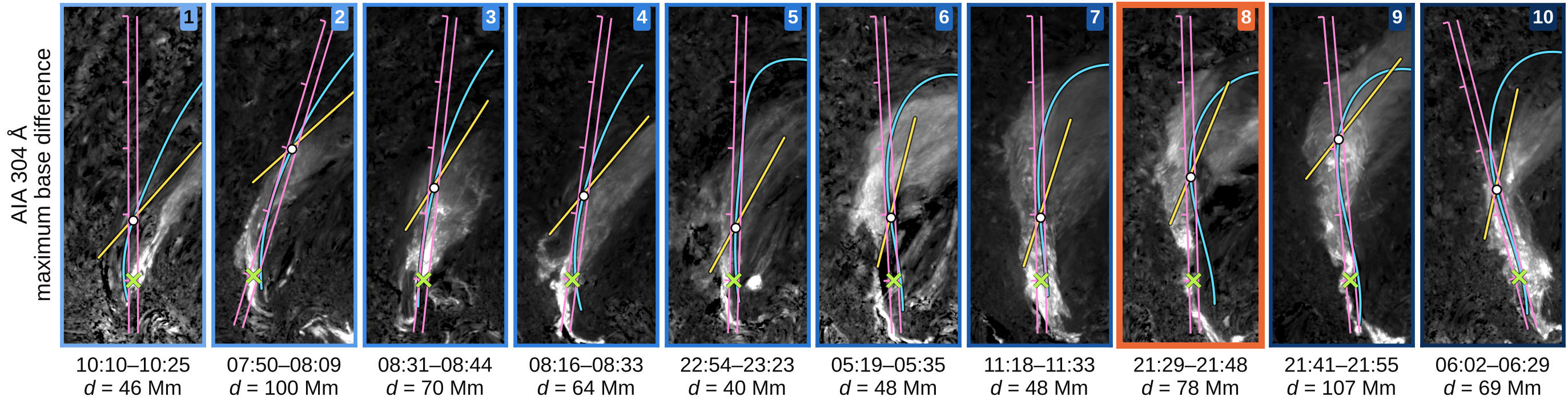}
\caption{Where the jet fronts were measured: the straight slice of every jet, in the same order as Fig.~1(c) of the Letter. Background: SDO/AIA 304\,\AA\ base difference, its maximum over the interval in which the jet front was marked (times below each panel, in UT: from 2\,min before the first to 2\,min after the last point marked in Fig.~\ref{fig:s13}); the base is the median of the frames 10--20\,min before the first marked point; square-root scaling. Each slice is a straight line through the jet base (lime cross; the centroid of the earliest brightening, Table~\ref{tab:s2}) and the measuring position (white dot), where the selected GONG slit (yellow) crosses the filament spine (cyan); spine and slit are rotated with the solar surface from the first GONG frame of the event. The slice runs from 40\,Mm behind the base to 200\,Mm beyond it and is 10\,arcsec wide (pink lines); the AIA intensity is averaged across this width. Pink ticks mark every 50\,Mm from the base, the distance axis of Fig.~\ref{fig:s13}. $d$: distance from the base to the measuring position. Base and measuring position are located on one AIA frame per event; the slice then stays fixed in the cut-outs, which are tracked with solar rotation. Every panel covers $150\times360$\,arcsec$^2$, centred on the middle of the slice; solar north is up and west to the right.}
\label{fig:s12}
\end{figure}

\begin{figure}[!htbp]
\centering
\includegraphics[width=\textwidth]{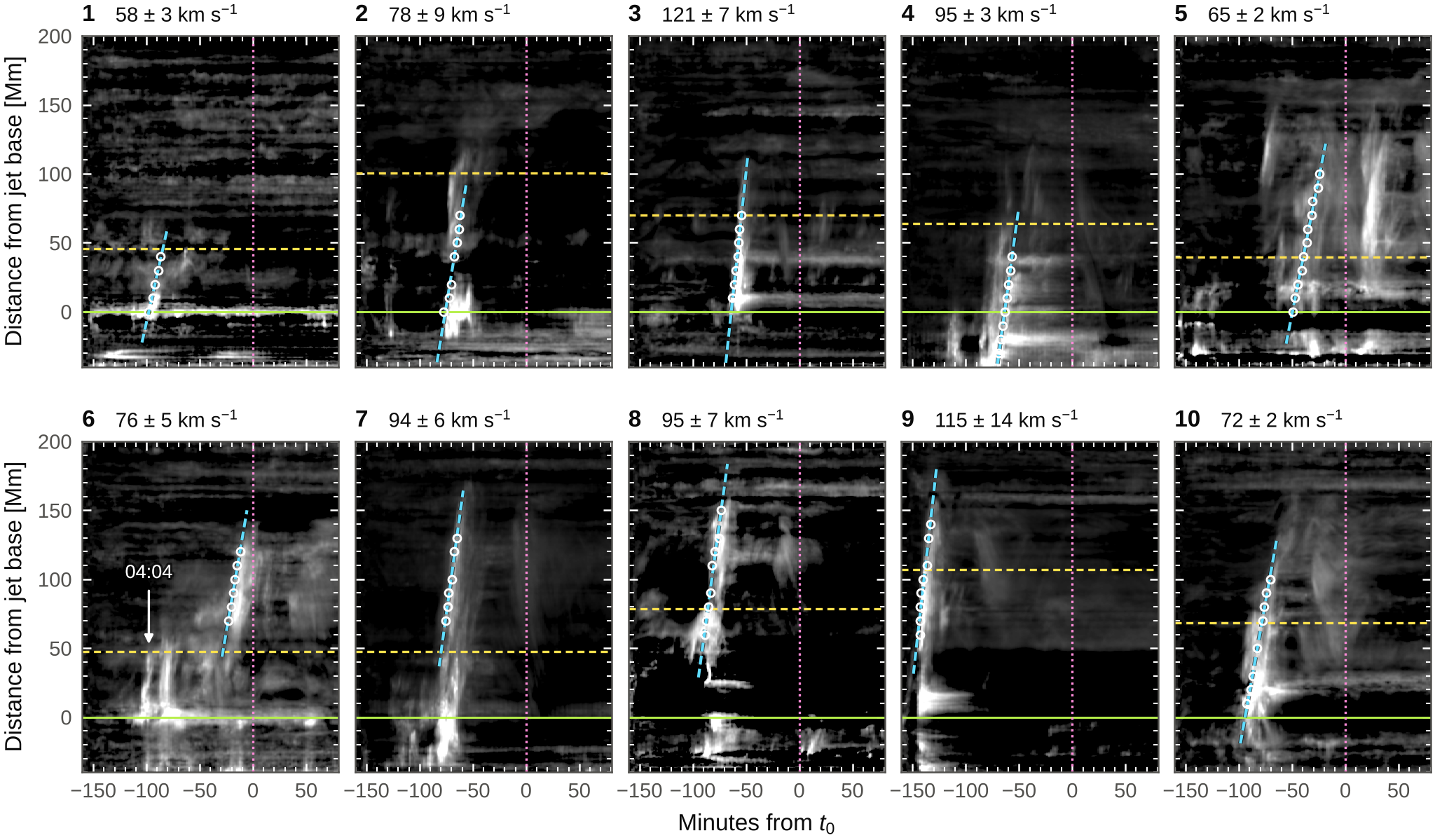}
\caption{The jets in AIA 304\,\AA\ along the straight slices of Fig.~\ref{fig:s12}: base difference (median of the first 10\,min subtracted), averaged across the 10-arcsec width of the slice, against time from the first turning point $t_0$ of the oscillation (dotted vertical line) and distance from the jet base (lime line; negative distances lie behind the base). Every panel covers the same interval, from 160\,min before to 80\,min after $t_0$, and $-40$ to 200\,Mm; square-root scaling. One calibration dark frame (2011 November 27, 21:00\,UT; panel~8) was discarded and bridged by interpolation. White circles: the leading edge of the jet front, marked by hand at every 10\,Mm on this diagram and on running-difference and intensity diagrams of the same slice (repeated marks at one distance averaged); dashed slanted line: least-squares fit to these points, whose slope is the speed given above the panel (with its 1$\sigma$ error) and whose crossing of the measuring position (dashed horizontal line) is the jet time of Table~1 of the Letter. The arrow in panel~6 marks an earlier jet (04:04\,UT) that faded at about the measuring position without triggering the oscillation. Darkening (not shown here) appears at fixed positions along the slices after the jets, with no dark material moving towards the footpoints.}
\label{fig:s13}
\end{figure}

\begin{figure}[!htbp]
\centering
\includegraphics[width=0.55\textwidth]{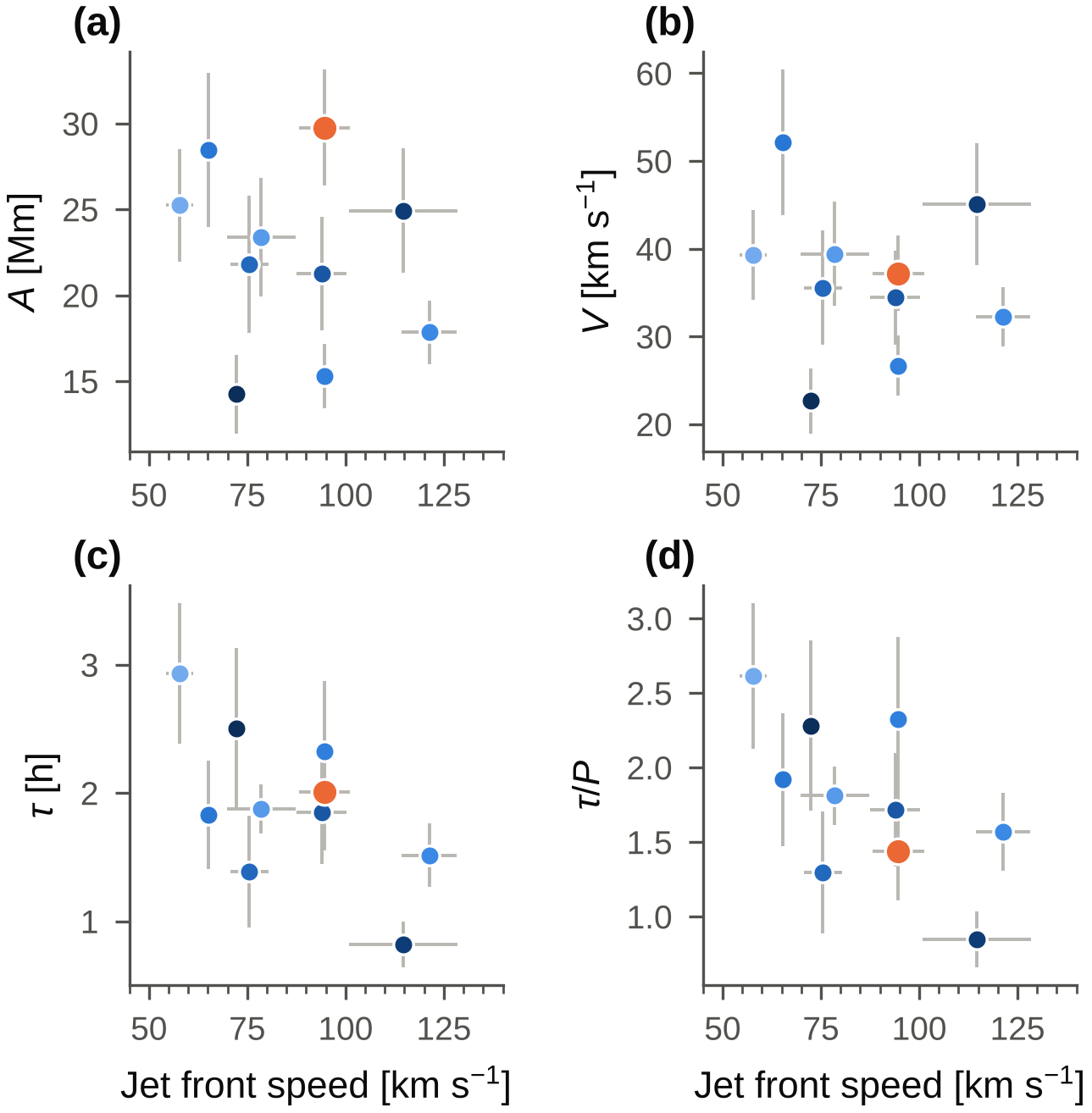}
\caption{Oscillation parameters against the plane-of-sky speed of the triggering jet: (a) displacement amplitude, (b) velocity amplitude, (c) damping time and (d) damping ratio. Symbols as in Fig.~2 of the Letter; horizontal bars: 1$\sigma$ errors of the jet speeds (Fig.~\ref{fig:s13}).}
\label{fig:s14}
\end{figure}

\begin{figure}[!htbp]
\centering
\includegraphics[width=\textwidth]{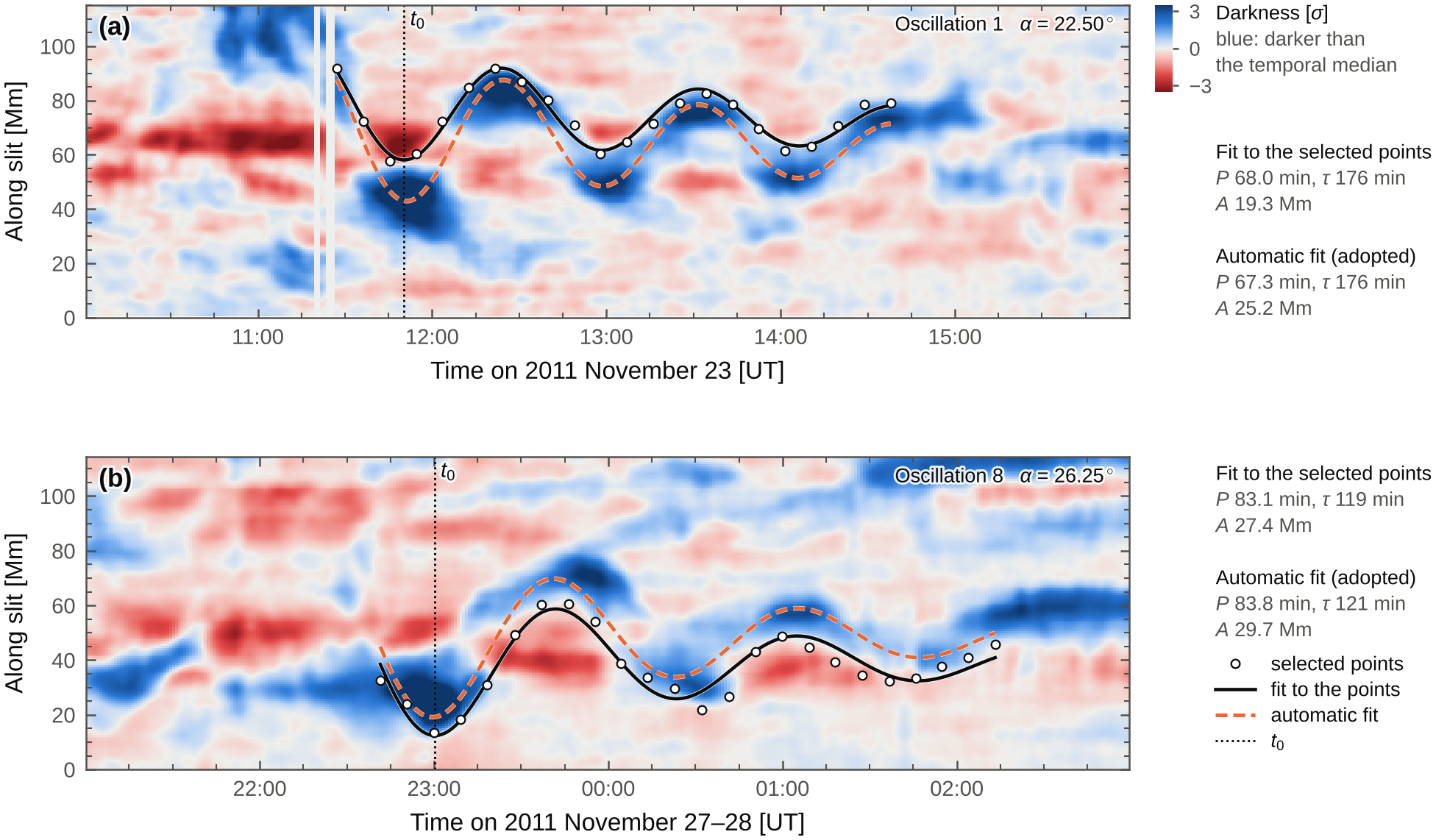}
\caption{The darkness map on which the automatic fit works, for (a) oscillation~1 and (b) oscillation~8, along the slits of Figs~B1 and \ref{fig:s8}. The darkness is the intensity deficit relative to the temporal median at each position along the slit, smoothed slightly and divided by the robust standard deviation; static dark structures such as the body of the filament therefore vanish, and the moving filament material appears in blue. White circles: manually selected points; black curve: fit of equation~(1) of the Letter to these points; orange dashed curve: automatic fit, i.e. the curve of the same model along which the darkness is largest, found by differential evolution with $t_0$ (dotted line) kept from the fit to the selected points. The values of the two fits are given beside the panels, with $A$ at $t_0$; the automatic fit is the adopted value of Table~1 of the Letter. In oscillation~1 the selected points lie on the upper edge of the dark thread, whereas the automatic fit follows its darkest part, which gives the same period but a larger amplitude. In oscillation~8 the two fits agree within the uncertainties, and both give the long period discussed in Section~4.1 of the Letter. The light vertical stripes in (a) are short data gaps, bridged by interpolation.}
\label{fig:s15}
\end{figure}

This supplementary material documents the measurement of all ten jet-triggered longitudinal oscillations analysed in the Letter. Fig.~\ref{fig:s1} shows the complete set of 25 time--space diagrams obtained with the rotating slits for oscillation~1, to illustrate how the oscillation direction $\alpha$ was selected. Figs~\ref{fig:s2}--\ref{fig:s10} show the measurement of oscillations~2--10 in the same format as Fig.~B1 of the Letter, which shows oscillation~1. All data are from GONG H$\alpha$ images at 1-min cadence, with the observing time of every frame taken from its header; distances are converted with 0.773\,Mm\,pixel$^{-1}$. Each oscillation is measured twice, by fitting equation~(1) of the Letter to manually selected points and by an automatic fit of the same equation to the time--space diagram; the adopted parameters of Table~1 of the Letter are those of the automatic fit (of the fit to the selected points for oscillations 5 and 7) and are listed in the captions and beside panel (b) of each figure, with the values of both fits beside panel (c). Panels (b) and (c) share the same axes and colours. Table~\ref{tab:s1} lists every individual measurement, including fits to the boundaries and the centre of the dark band, and Fig.~\ref{fig:s11} shows this thread-width test for oscillation~8. Figs~\ref{fig:s12}--\ref{fig:s14} and Table~\ref{tab:s2} document the triggering jets in SDO/AIA 304\,\AA\ (1-min cadence): Fig.~\ref{fig:s12} shows where the slices along which the jet fronts were measured lie, Fig.~\ref{fig:s13} the time--space diagrams along these slices with the fronts marked by hand, and Fig.~\ref{fig:s14} the jet speeds against the oscillation parameters. Finally, Fig.~\ref{fig:s15} shows, for oscillations~1 and 8, the darkness map on which the automatic fit works, together with the selected points and both fits.

\begin{table}[!htbp]
\centering
\caption{Individual measurements of the ten oscillations: period $P$ (min), damping time $\tau$ (min) and displacement amplitude $A$ (Mm) at the first turning point $t_0$, from the fit to the manually selected points, the automatic fit to the time--space diagram, and fits to the half-depth upper boundary, the centre and the lower boundary of the dark band (upper and lower refer to the orientation of the time--space diagrams). All fits of one oscillation use the same $t_0$. --: automatic search without a stable solution. $\dagger$: track lost during part of the oscillation, not used in the statistics of Section~4.3 of the Letter.}
\label{tab:s1}
\small
\setlength{\tabcolsep}{3.2pt}
\begin{tabular}{r|ccc|ccc|ccc|ccc|ccc}
\hline
 & \multicolumn{3}{c|}{Selected points} & \multicolumn{3}{c|}{Automatic} & \multicolumn{3}{c|}{Upper boundary} & \multicolumn{3}{c|}{Centre} & \multicolumn{3}{c}{Lower boundary} \\
No. & $P$ & $\tau$ & $A$ & $P$ & $\tau$ & $A$ & $P$ & $\tau$ & $A$ & $P$ & $\tau$ & $A$ & $P$ & $\tau$ & $A$ \\
\hline
1 & 68.0 & 176 & 19.3 & 67.3 & 176 & 25.2 & 69.3 & 134 & 18.9 & 68.5 & 103 & 14.2 & 67.6 & 68 & 11.5 \\
2 & 58.0 & 112 & 16.7 & 62.1 & 112 & 23.4 & 61.0 & 72 & 19.6 & 62.1 & 66 & 23.2 & 65.6 & 57 & 24.1 \\
3 & 57.4 & 96 & 19.3 & 57.9 & 91 & 17.8 & 53.3 & 82 & 15.8 & 53.2 & 72 & 17.0 & 53.1 & 67 & 18.4 \\
4 & 56.5 & 79 & 16.3 & 60.0 & 139 & 15.3 & 57.2 & 31 & 25.2 & 61.7 & 43 & 18.5 & 65.2 & 63 & 12.5 \\
5 & 57.2 & 110 & 28.5 & \multicolumn{3}{c}{--} & 59.7 & 49 & 50.0 & 56.4 & 56 & 41.4 & 56.4 & 65 & 35.5 \\
6 & 62.7 & 98 & 14.6 & 64.2 & 83 & 21.8 & 63.4 & 243 & 11.6 & 64.6 & 94 & 16.9 & 64.4 & 61 & 18.9 \\
7 & 64.7 & 111 & 21.3 & \multicolumn{3}{c}{--} & 61.1 & 360 & 4.2 & 65.0 & 90 & 7.1 & 102.8 & 18 & 59.8$^{\dagger}$ \\
8 & 83.1 & 119 & 27.4 & 83.8 & 121 & 29.7 & 86.6 & 84 & 7.9 & 85.3 & 108 & 11.6 & 84.0 & 93 & 18.6 \\
9 & 63.4 & 64 & 18.0 & 57.9 & 49 & 24.9 & 65.0 & 49 & 21.1 & 65.3 & 46 & 19.0 & 70.3 & 35 & 15.8 \\
10 & 64.4 & 126 & 15.2 & 65.9 & 150 & 14.2 & 69.2 & $>$1000 & 5.9$^{\dagger}$ & 66.5 & 151 & 7.7 & 60.1 & 35 & 16.0 \\
\hline
\end{tabular}
\end{table}

\FloatBarrier
\begin{table}[!htbp]
\centering
\caption{The triggering jets in AIA 304\,\AA. Arrival: time at which the jet front reached the measuring position; $\Delta t$: delay from that time to the first turning point $t_0$; $v_{\rm jet}$: plane-of-sky speed of the front along the straight slice of Fig.~\ref{fig:s12}, from a least-squares fit to the front marked by hand (Fig.~\ref{fig:s13}), with its 1$\sigma$ error; base and measuring position in Carrington coordinates; $d$: distance from the jet base to the measuring position.}
\label{tab:s2}
\small
\begin{tabular}{rcccccccc}
\hline
No. & Arrival & $\Delta t$ & $v_{\rm jet}$ & \multicolumn{2}{c}{Base (deg)} & \multicolumn{2}{c}{Measuring position (deg)} & $d$ \\
 & (d hh:mm) & (min) & (km\,s$^{-1}$) & lon & lat & lon & lat & (Mm) \\
\hline
1 & 23 10:26 & 85 & $58\pm3$ & 222.7 & 19.9 & 221.1 & 23.9 & 46 \\
2 & 24 08:15 & 55 & $78\pm9$ & 220.8 & 19.8 & 221.4 & 28.3 & 100 \\
3 & 25 08:43 & 54 & $121\pm7$ & 222.5 & 20.7 & 222.3 & 26.9 & 70 \\
4 & 26 08:36 & 52 & $95\pm3$ & 221.2 & 21.7 & 221.7 & 27.3 & 64 \\
5 & 26 23:06 & 40 & $65\pm2$ & 221.5 & 20.5 & 221.7 & 24.0 & 40 \\
6 & 27 05:17 & 28 & $76\pm5$ & 221.4 & 21.8 & 221.4 & 26.1 & 47 \\
7 & 27 11:16 & 80 & $94\pm6$ & 221.0 & 21.4 & 221.2 & 25.6 & 48 \\
8 & 27 21:34 & 86 & $95\pm7$ & 220.4 & 21.7 & 221.0 & 28.7 & 78 \\
9 & 28 21:48 & 138 & $115\pm14$ & 220.4 & 22.0 & 222.1 & 31.7 & 107 \\
10 & 29 06:19 & 78 & $72\pm2$ & 220.9 & 21.3 & 220.7 & 27.3 & 69 \\
\hline
\end{tabular}
\end{table}

